\documentclass[journal]{IEEEtran}
\usepackage[dvipsnames]{xcolor}
\normalsize

\usepackage{cite}
\usepackage{amsmath,amssymb,amsfonts}
\usepackage{algorithm}
\usepackage{algorithmic}
\usepackage{graphicx}
\usepackage{textcomp}
\usepackage[caption=false,font=footnotesize]{subfig}

\usepackage{mathtools} 
\usepackage{amsthm}
\usepackage{tabularx}
\usepackage{multirow}
\usepackage[utf8]{inputenc}
\usepackage[export]{adjustbox}
\usepackage{wrapfig}
\usepackage{setspace}
\usepackage{setspace,lipsum}
\usepackage{url}
\usepackage[T1]{fontenc} 
\usepackage{float}

\newcommand{\mF}{\mathcal{F}}
\newcommand{\mA}{\mathcal{A}}

\newcommand{\tP}{{\widetilde P}}

\DeclareMathOperator{\wt}{wt}

\DeclareMathAlphabet{\mathcalbf}{OMS}{pzc}{b}{n}

\newtheorem{lemma}{Lemma}
  
\newtheorem{proposition}{Proposition}
\newtheorem{corollary}{Corollary}

\newtheorem{example}{Example}

\begin{document}

\title{
Pareto-Optimal Frozen Sets for Polar Codes under SCL Decoding with Any List Size: Trade-offs Between ML Performance and SCL Complexity Bounds
}
\author{Vera Miloslavskaya, \IEEEmembership{Member,~IEEE}
\thanks{This work has been submitted to the IEEE for possible publication. Copyright may be transferred without notice, after which this version may no longer be accessible.}}




\maketitle

\begin{abstract}

We propose a low-complexity algorithm guaranteeing Pareto-optimal frozen sets for polar codes 
under successive cancellation list (SCL) decoding. 
The algorithm recursively constructs a family of frozen sets for two conflicting closed-form objectives: maximum-likelihood (ML) decoding error probability estimated via the union bound parameterized by the ensemble-averaged weight distribution and an interpolated bound on average SCL list size required for the ML performance. The interpolated bound generalizes lower and upper bounds from published research, enabling additional flexibility in frozen set design while maintaining theoretical rigor.
To the best of our knowledge, this is the first algorithm with formal optimality guarantees 
for the best possible trade-offs between the ML decoding error probability and average SCL list size bounds, distinguishing it from prior heuristic methods. 
Simulations demonstrate that polarization-adjusted convolutional (PAC) codes with the proposed frozen sets and precoded polar codes with near-uniformly distributed frozen bit expressions and 
the proposed frozen sets 
outperform or match state-of-the-art codes in frame error rate
across SCL decoding list sizes greater than one, 
while requiring only a few seconds for frozen set design. These results demonstrate viability for next-generation wireless systems requiring high reliability and 
low computational overhead, with particular relevance for beyond 6G standards. 

\end{abstract}
\begin{IEEEkeywords}
Polar codes, maximum-likelihood decoding, successive cancellation list decoding.
\end{IEEEkeywords}  


\IEEEpeerreviewmaketitle

\section{Introduction}

Polar codes, adopted in 5G and candidate for 6G, achieve channel capacity with low decoding complexity \cite{arikan2009channel}, \cite{polarNR2018}. However, the classical frozen set design based on bit-channel reliability performs poorly for advanced decoders. This work addresses the design of frozen sets with provable optimality guarantees.

The original polar code construction \cite{arikan2009channel} determines the set of frozen bit indices as the set of least reliable bit-channels. This approach minimizes an upper bound on the successive cancellation (SC) decoding error probability \cite{arikan2009channel}. The resulting polar codes perform well under SC decoding but are unsatisfactory under advanced decoding schemes such as SC list (SCL) \cite{tal2015list}, whose performance is between the SC and maximum-likelihood (ML) decoding performances. 
Addressing this limitation, researchers have proposed numerous hybrid approaches that balance the SC and ML decoding error probabilities. This includes interpolation toward Reed-Muller frozen sets \cite{mondelli2014from}, \cite{rmpolar2014tse} or extended BCH (eBCH) frozen sets \cite{trifonov2016subcodes}, with the latter offering superior error-correction performance. The Reed-Muller frozen set was also employed in the original design of the polarization-adjusted convolutional (PAC) codes \cite{Arkan2019FromSD}. 
Outer code concatenation (particularly cyclic redundancy check (CRC)) offers a practical design approach to boost error correction capability. While effective for 5G owing to its simple implementation and compact specification, this method lacks theoretical optimality guarantees and relies on pre-selected code structures: high-index information bits become frozen bits equal to linear combinations of information bits with lower indices.
Reliability-based frozen set structures in which low-weight\footnote{The weight of an index stands for the Hamming weight of the binary expansion of a given integer index.} high-index information bits become frozen bits can be found in \cite{Qingshuang2017EfficientCC,trifonov2017randsubcodes, trifonov2020randsubcodes, milos2024Adapt}. Polar code design methods for SCL are typically heuristic and do not guarantee optimality. 
In our recent work \cite{milos2025-ML-SC}, we developed a method for constructing frozen sets with the best possible trade-off between the SC and ML decoding error probability estimates for precoded polar codes with near-uniformly distributed frozen bit expressions. These designs rely heavily on the bit-channel reliabilities and SC decoding error probability bound.

For a long time, the closed-form bound on the SC decoding error probability has been used as the main analytical objective for ensuring efficient decoding by SCL with a moderate list size. SCL simulation-based objectives for designing codes decoded by SCL have also been popular. Artificial intelligence (AI) is often leveraged to solve the polar code optimization problem with the simulation-based SCL frame error rate (FER) as the objective. 
AI-based methods (genetic algorithms \cite{Elkelesh2019,Elkelesh2019conf,Huang2020,Tonnellier2021SystPAC}, reinforcement learning and neural networks \cite{Huang2020,Huang2019ReinforcementLF,NestedAttention2021, milos2024Reinf,milos2024Adapt}) achieve good empirical performance but lack optimality guarantees. The extensive search space and computational demands of simulation-based evaluation limit their practical deployment.

The closed-form bound on average SCL list size required to approach the ML performance \cite{Coskun2022InfTheor} offers an alternative design criterion. However, this bound has been limitedly used for frozen set design because it is not sufficiently tight for fair frozen set comparison, and finding frozen sets minimizing this bound lacked direct algorithmic solutions. In our work \cite{milos2025pareto} adjusted the bound and employed genetic algorithms to solve the minimization problem; however, genetic algorithms are heuristic and do not guarantee optimality.

In this paper, we solve the problem of Pareto-optimal frozen set design 
with dual objectives: ML decoding error probability bound (FER union 
bound parameterized by ensemble-averaged weight distribution \cite{PreTransformedSpectrum2021}), and bound on average SCL list size required to approach ML performance \cite{Coskun2022InfTheor}. 
As a supporting contribution, we introduce an interpolated bound on average SCL list size that generalizes the lower and upper bounds from \cite{Coskun2022InfTheor}, providing additional flexibility in frozen set design.
Our main contributions are as follows: First, a theoretical analysis of frozen set Pareto-optimality with respect to the 
dual objectives (ML bound, interpolated bound) and an auxiliary objective to enable recursive design. 
Second, a new low-complexity memory-efficient algorithm guarantees to produce Pareto-optimal frozen sets, which is the first algorithm with Pareto-optimality for these objectives to the best of our knowledge.
This distinguishes our approach from our prior work \cite{milos2025pareto}, which employed 
heuristic genetic algorithms without any optimality guarantees, and from \cite{milos2025-ML-SC}, which used SC decoding error probability rather than average SCL list size as an optimization objective.
The proposed algorithm has low computational complexity: Pareto-optimal frozen sets for code length $512$ and all SCL list sizes were generated in three seconds with efficient memory usage. SCL decoding simulations show that PAC codes with our frozen sets and precoded polar codes with near-uniformly distributed frozen bit expressions and our frozen sets outperform or match state-of-the-art under SCL with any list size greater than one. 

This paper is organized as follows. Section~\ref{sPreliminaries} reviews polar codes and bounds characterizing ML performance and SCL list size requirements. Section~\ref{sProposed} presents the proposed Pareto-optimal frozen set design approach, including the interpolated bound, theoretical foundations (Lemmas and Propositions), and Algorithm~\ref{alg:ML_D_Alg} with complexity analysis. Section~\ref{sNumerical} provides numerical results, including parameter sensitivity analysis and comparisons with state-of-the-art designs under SCL decoding.

\section{Preliminaries}
\label{sPreliminaries}
This section reviews polar codes and closed-form bounds for their ML performance and SCL list size for near ML decoding.  

\subsection{Polar Codes}

A polar code is defined by an integer $n$ and a frozen set $\mF\subseteq [2^n]$, where $[2^n]\triangleq\{0,\dots,2^n-1\}$. The code length and dimension are $N=2^n$ and $K=N-|\mF|$, respectively, where $|\mF|$ is the cardinality of set $\mF$. Codewords are generated as 
$c=u\cdot G^{\otimes n}$ \cite{arikan2009channel}\footnote{The bit-reversal permutation matrix $B$ is 
omitted since $u\cdot B\cdot G^{\otimes n}=u\cdot G^{\otimes n}\cdot B$, and 
the proposed techniques extend naturally to permuted polar codes.}, where $G\triangleq\big(\begin{smallmatrix}1&0\\1&1
\end{smallmatrix}\big)$, $G^{\otimes n}$ denotes the $n$-fold Kronecker product, 
and $u_i$ for $i\in\mA\triangleq[N]\setminus\mF$ 
are information bits, while $u_i$ for $i\in\mF$ are frozen bits. The set $\mA$ is termed the information set. 

In the original polar code construction \cite{arikan2009channel}, each frozen bit $u_i$, $i\in\mF$, is assigned a fixed value, such as zero. In generalized polar code constructions, frozen bit $u_i$ is equal to a linear combination of $u_0,\dots,u_{i-1}$ \cite{trifonov2013polar}, which is called the frozen bit expression. We refer to these codes as precoded polar codes.

\subsection{ML Performance}
\label{sPeML}

The most widely used closed-form bound on FER under ML decoding is the union bound \cite{Sason2006PeMLtutorial}. 
For AWGN with BPSK modulation, the truncated union bound for a binary linear code of 
length $N$ with $W_t$ codewords of weight $t$ is given by
\begin{equation}
\sum_{t=1}^{N'} W_t \cdot Q(\sqrt{t}/\sigma),
\label{eq:union}
\end{equation}
where $N'\leq N$ and $Q(x)\triangleq \frac{1}{2\pi} \int_x^{\infty} e^{-z^2/2} dz$ is the 
Q-function of the standard normal distribution, and $\sigma$ denotes the noise 
standard deviation. The sequence $(W_1,\dots,W_N)$ is referred to as the weight distribution. 

For low-dimensional codes, the weight distribution can be obtained by exhaustive 
enumeration of all codewords. However, the exponential growth in the number of 
codewords with increasing dimension renders this approach computationally 
infeasible for moderate-to-long codes at intermediate rates. Exceptions exist 
for specific weight distribution components of highly structured codes.

While the exact weight distribution of moderate-to-long precoded polar codes is computationally infeasible, the ensemble-averaged weight distribution obtained by averaging across all precoded polar codes with identical frozen set $\mF$ can be computed efficiently \cite{PreTransformedSpectrum2021}.
Given $N$ and $\mA\triangleq[N]\setminus\mF$ of cardinality $K$, the average number $\overline{W}_{t}$ of $t$-weight codewords 
is determined by the closed-form recursion \cite{PreTransformedSpectrum2021,Chiu2023DesignP} 
\begin{align}
    &\overline{W}_{t}=\sum_{\substack{i\in\mA \\ 2^{\wt(i)}\leq t}} 2^{K-|\mA\cap \{ 0,\dots,i\}|} P(N,i,t), \label{eq:W} \\
 &P(N,i,t)=\nonumber\\
 &\quad\quad\begin{cases}
    \displaystyle\sum_{\substack{t'=2^{\wt(i)} \\ t-t'\mathrm{ is\, even}}}^{\min(t, N/2)} P(N/2,i,t')\frac{\binom{N/2-t'}{(t-t')/2}}{2^{N/2-t'}},\quad i\in [N/2],
    \nonumber \\ 
    P(N/2,i-N/2,t/2),\quad i\in [N]\setminus [N/2], t \mathrm{\,is\, even}, \\ 0,\quad i\in [N]\setminus [N/2], t \mathrm{\,is\, odd},\end{cases}
\end{align}
where $P(2,0,1)=P(2,1,2)=1$, $P(N,i,t)=0$ when ($i=0$ and $t$ is even) or ($i>0$ and $t$ is odd), and $\wt(i)$ is the Hamming weight of the binary expansion of integer $i$. 

The worst-case computational complexity scales as $O(N^3)$ \cite[Section III-C]{PreTransformedSpectrum2021}. 
This ensemble-averaged weight distribution serves as a proxy for the weight 
distribution of individual precoded polar codes. 

The substitution of the ensemble-averaged weight distribution into the truncated union bound results in the approximate union bound for precoded polar codes with the information set $\mA$: 
\begin{equation}
\tP_{\mathrm{ML}} (\mA)\triangleq \sum_{j=1}^{|\mA|} 2^{|\mA|-j} p_{\mA_j},\label{eq:aprUnion}
\end{equation}
where $\mA_j$ is the $j$-th smallest element of set $\mA$, and $p_i\triangleq\sum_{t=2^{\wt(i)}}^{N'} Q(\sqrt{t}/\sigma) P(N,i,t)$ \cite{milos2025-ML-SC}, $N'\leq N$.
It follows from this equation that $\tP_{\mathrm{ML}} (\mA)$ can be computed recursively by applying  
\begin{equation}
\tP_{\mathrm{ML}} (\mA)=2\tP_{\mathrm{ML}}(\mA\setminus\{ \mA_{|\mA|} \})+p_{\mA_{|\mA|}}. 
\label{eq:PeMLrecurs}
\end{equation}

\subsection{SCL Decoding with Near ML Performance}
\label{sOrigDm}

The SCL decoder has time complexity $O(L N \log(N))$ 
and space complexity $O(L N)$ \cite{tal2015list}, where $L$ denotes the list size. 
FER performance experimentally improves with increasing $L$, albeit at the cost of higher 
computational and memory requirements. Work \cite{Coskun2022InfTheor} derived bounds on the list size $L$ required for SCL to achieve near-ML performance. Following the analysis in \cite[Section III-A and Fig. 1]{Coskun2022InfTheor}, the required $\log_2(L)$ at the $m$-th decoding stage is characterized via conditional entropy lower and upper bounds:
\begin{equation}
\bar D^{\mathrm{low}}_m=\begin{cases} \bar D^{\mathrm{low}}_{m-1}+H_m, & m\in\mA, \\ \max(\bar D^{\mathrm{low}}_{m-1}-(1-H_m), 0), & m\in\mF,\end{cases}
    \label{eq:lower}
\end{equation}
\begin{equation}
\bar D^{\mathrm{up}}_m=\begin{cases} \bar D^{\mathrm{up}}_{m-1}+H_m, & m\in\mA, \\ \bar D^{\mathrm{up}}_{m-1}, & m\in\mF,\end{cases}
\label{eq:upper}
\end{equation}
where $m\in [2^n]$, $\bar D^{\mathrm{low}}_{-1}=\bar D^{\mathrm{up}}_{-1}=0$, and $H_m$ is the entropy of the $m$-th bit-channel. \cite[Remark 2]{Coskun2022InfTheor} proposed to use $D^{\mathrm{low}}_m$ 
as a code design criterion. \cite[Section V-A]{Coskun2022InfTheor} suggested lowering the peak value, which implies minimization of $\max_{m\in [N]} D^{\mathrm{low}}_m$.   

The bit-channel entropy 
$H_m$ can be expressed as $1-I_m$, where $I_m$ is the mutual 
information of the $m$-th bit-channel, estimated recursively via analytical approximations \cite[Eqs. (9), (10), (26)]{Brannstrom2005J} for AWGN with BPSK 
modulation. Applications of this approximation to polar codes are detailed in \cite[Eqs. (4.1), (4.2), (4.6), (4.7)]{dosio2016MutInf}.

\section{Proposed Method}
\label{sProposed}

In this section, we introduce our Pareto-optimal frozen set design for precoded polar codes 
with high error-correction capability under SCL decoding with any list size. 
The frozen set Pareto-optimality implies that it is impossible to construct 
a feasible frozen set that improves any selected objective without worsening at least one other.
The first optimization objective is the approximate union bound~\eqref{eq:aprUnion} that 
estimates the FER under ML decoding. The second objective, 
characterizing the list size required for SCL to approach the ML performance, is introduced in Section~\ref{sOptObjectives}. 
Due to the conflicting nature of these objectives, a single globally optimal frozen set does not exist; 
the best trade-offs are achieved by Pareto-optimal frozen sets. 
We provide a high-level description of the proposed approach for solving 
the multi-objective optimization problem in Section~\ref{sOverview}, 
theoretical analysis proving that Pareto-optimal frozen sets can be constructed recursively by augmenting those of smaller cardinality
and eliminating dominated frozen sets in Section~\ref{sTheory}, an algorithm to construct these frozen sets in Section~\ref{sML-D-Algorithm},
and its complexity analysis in Section~\ref{sComplAnalysis}.

\subsection{Optimization Objectives}
\label{sOptObjectives}

It can be seen from Eqs.~\eqref{eq:lower}--\eqref{eq:upper} that the difference between the lower bound $\bar D^{\mathrm{low}}_m$ and upper bound $\bar D^{\mathrm{up}}_m$ consists in 
subtraction of $(1-H_m)$ for $m\in\mF$ in Eq.~\eqref{eq:lower}. Note that ``$1$'' in $(1-H_m)$ is an upper bound for the conditional entropy\footnote{The conditional entropy is $H(U_m|Y_0,\dots,Y_{N-1},U_{\mF\cap [m]})$, where $U_m$ is the random variable corresponding to the $m$-th input (nonfrozen or frozen) bit, $U_{\mF\cap [m]}$ includes $U_j$ with $j\in \mF\cap [m]$, and $Y_j$ is the random variable corresponding to the $j$-th received symbol. In our work \cite{milos2025pareto}, we derived a bound for this conditional entropy; however, this bound is computationally unsuitable for the optimization techniques proposed in this paper. }, whose true value is between $H_m$ and $1$. To compensate for this discrepancy, we multiply $(1-H_m)$ by a real-valued parameter $\alpha\in [0,1]$. 
This results in the following interpolated bound for the expected binary logarithm of $L$ at the $m$-th decoding stage: 
\begin{equation}
\bar D^{\mathrm{int}}_m=\begin{cases} \bar D^{\mathrm{int}}_{m-1}+H_m, & m\in\mA, \\ \max(\bar D^{\mathrm{int}}_{m-1}-\alpha(1-H_m), 0), & m\in\mF.\end{cases}
    \label{eq:Dint}
\end{equation}
It can be seen that $\bar D^{\mathrm{int}}_m$ interpolates between the lower bound $\bar D^{\mathrm{low}}_m$ and upper bound $\bar D^{\mathrm{up}}_m$. The closer $\alpha$ to $0$, the closer $\bar D^{\mathrm{int}}_m$ to $\bar D^{\mathrm{up}}_m$. The closer $\alpha$ to $1$, the closer $\bar D^{\mathrm{int}}_m$ to $\bar D^{\mathrm{low}}_m$.  
Numerical results in Section~\ref{sNumerical} show that $\alpha=0.7$ is feasible to achieve low FER under SCL. We use frozen set optimization objective $\max_{m\in [N]} \bar D^{\mathrm{int}}_m$ instead of $\max_{m\in [N]} \bar D^{\mathrm{low}}_m$ used in \cite{Coskun2022InfTheor}. 

\subsection{Overview}
\label{sOverview}
We provide an overview of our frozen set design approach in the style of a well-known SCL decoder. As the SCL decoding algorithm, the proposed frozen set design algorithm traverses a directed acyclic graph, branching, and pruning paths based on a score. 
A path in our directed acyclic graph is a binary sequence $f_0^\eta\triangleq(f_0,\dots,f_\eta)$, where $f_i=1$ or $f_i=0$ indicates that the $i$-th input bit is frozen or nonfrozen, respectively, $0\leq i\leq\eta<N$. 

In SCL, a path score is a real-valued scalar. Our path score is given by a triplet rather than a scalar for the following reasons. Since we are interested in frozen sets with the best trade-offs between $\tP_{\mathrm{ML}}$ and $\max_{m\in[N]}\bar D^{\mathrm{int}}_m$, we employ $\tP_{\mathrm{ML}}$ and $\max_{m\in[\eta]}\bar D^{\mathrm{int}}_m$ as the first two elements of the score for frozen path $f_0^{\eta}$. Additionally, we use $\bar D^{\mathrm{int}}_{\eta-1}$ as the third element of the score. 
Our lemmas, propositions, and corollaries justify the suitability of the proposed triplet score for recursive frozen set design. 
Based on our theoretical analysis, the proposed algorithm iteratively extends frozen paths that are Pareto-optimal with respect to our triplet score. 
Similarly to SCL, the proposed approach includes path splitting, pruning, and selection:   
\begin{itemize}
\item Path splitting: All possible values of the index of the next nonfrozen bit are considered.
\item Pruning: Paths of the same length are compared, and dominated paths with respect to the multi-objective $(\tP_{\mathrm{ML}},\max_{m\in[\eta]}\bar D^{\mathrm{int}}_m,\bar D^{\mathrm{int}}_{\eta})$ are pruned.
\item Selection: When paths of length $\eta=N$ are constructed, Pareto-optimal frozen sets with respect to the multi-objective $(\tP_{\mathrm{ML}},\max_{m\in[N]}\bar D^{\mathrm{int}}_m)$ are selected. 
\end{itemize}
Path splitting and pruning are scheduled to ensure low time complexity and memory consumption. Different from SCL, the proposed approach guarantees Pareto-optimality, as proven in Section~\ref{sTheory}.

\subsection{Constraints on Frozen Paths}
\label{sConstr}
We incorporate constraints on the structure of frozen paths. 
A well-known example of such constraints is freezing bits corresponding to low-weight rows of 
the polar transform matrix. This ensures that the code minimum distance is above a certain threshold
and reduces the search space size. 
Another common frozen set constraint consists in freezing less reliable bit-channels to limit the error probability under SC decoding. In our work \cite{milos2025pareto}, we have considered several constraints on the frozen set structure that reduce the search space during frozen set design without affecting the error correction capability of the resulting codes. 

We formalize the constraints on the structure of the frozen path $f_0^\eta$ as follows: 
\begin{equation}
f_i\in\mathbf{s}_i\; \mathrm{for\, all}\; 0\leq i\leq\eta,
\label{eq:constr}
\end{equation}
where    $\mathbf{s}_0^{N-1}\in \{\{0\},\{1\},\{0,1\}\}^{N}$. When $\mathbf{s}_i=\{1\}$, the $i$-th bit is always frozen. When $\mathbf{s}_i=\{0\}$, the $i$-th bit is always nonfrozen. When $\mathbf{s}_i=\{0,1\}$, the $i$-th bit might be frozen or nonfrozen. The unconstrained case is included as a special case: $\mathbf{s}_i=\{0,1\}$ for all $i\in [N]$. In what follows, all considered frozen paths satisfy constraint~\eqref{eq:constr}, unless otherwise mentioned. 

\subsection{Theoretical Analysis}
\label{sTheory}

We denote our triplet score $(\tP_{\mathrm{ML}},\max_{m\in[\eta]}\bar D^{\mathrm{int}}_m,\bar D^{\mathrm{int}}_{\eta})$ for path $f_0^{\eta}$ as $\Psi(f_0^{\eta})=(\Psi_{\mathrm{PeML}}(f_0^{\eta}),\Psi_{\mathrm{maxD}}(f_0^{\eta}),\Psi_{\mathrm{curD}}(f_0^{\eta}))$. We say that one frozen path $\hat f_0^{\eta}$  \emph{dominates} another frozen path $f_0^{\eta}$ if the Hamming weight $\wt(\hat f_0^{\eta})=\wt( f_0^{\eta})$, the triplet score $\Psi(\hat f_0^{\eta})\neq\Psi(f_0^{\eta})$ and $\forall i\in\{\mathrm{PeML},\mathrm{maxD},\mathrm{curD}\}$ $\Psi_i(\hat f_0^{\eta})\leq\Psi_i(f_0^{\eta})$. Note that the dominance relation is defined for frozen paths of the same length and the same Hamming weight. We treat frozen paths of different lengths and weights as incomparable. A frozen path $f_0^\eta$ for which does not exist dominating $\hat f_0^\eta$ 
is referred to as \emph{Pareto-optimal}. That is, a frozen path $f_0^\eta$ satisfies Pareto-optimality when 
no alternative path $\hat f_0^\eta$ of identical length and weight 
yields a better score triplet $\Psi$.

The set of all Pareto-optimal solutions is referred to as the \emph{Pareto set}. 
We denote the Pareto set of paths $f_0^\eta$ with $K$ nonfrozen bits satisfying constraint~\eqref{eq:constr} by $F(\eta,K)$. All paths in  $F(\eta,K)$ have length $\eta+1$ and Hamming weight $\eta+1-K$, and these paths are Pareto-optimal under constraint~\eqref{eq:constr}. If $f_0^\eta$ belongs to $F(\eta,K)$, then there does not exist $\hat f_0^\eta$ that dominates $f_0^\eta$.

In what follows, we first prove that if a path is Pareto-optimal, then its subpath is also Pareto-optimal and then prove that $f_0^\eta\in F(\eta,K)$
can be constructed recursively by appending elements to shorter Pareto-optimal paths.

\begin{lemma}
\label{lem:shortened_f0}
If a path $(f_0^\eta,0)\in F(\eta+1,K)$, then $f_0^\eta\in F(\eta,K-1)$.
\end{lemma}
\begin{proof}
Assume that there exists $(f_0^\eta,0)\in F(\eta+1,K)$ such that $f_0^\eta\notin F(\eta, K-1)$. Then, there exists a path $\hat f_0^\eta$ that dominates $f_0^\eta$, i.e., $\wt(\hat f_0^\eta)=\wt(f_0^\eta)$, the triplet score $\Psi(\hat f_0^\eta)\neq\Psi(f_0^\eta)$, and $\forall i\in\{\mathrm{PeML},\mathrm{maxD},\mathrm{curD}\}$ $\Psi_i(\hat f_0^\eta)\leq\Psi_i(f_0^\eta)$. Based on this and the definition of $\Psi$, we have:
\begin{itemize}
\item $\Psi_{\mathrm{PeML}}(\hat f_0^\eta,0)=2\Psi_{\mathrm{PeML}}(\hat f_0^\eta)+p_{\eta}\leq 2\Psi_{\mathrm{PeML}}( f_0^\eta)+p_{\eta}=\Psi_{\mathrm{PeML}}(f_0^\eta,0)$,
\item $\Psi_{\mathrm{curD}}(\hat f_0^\eta,0)=\Psi_{\mathrm{curD}}(\hat f_0^\eta)+H_\eta\leq \Psi_{\mathrm{curD}}(f_0^\eta)+H_\eta=\Psi_{\mathrm{curD}}(f_0^{\eta},0)$. 
\item $\Psi_{\mathrm{maxD}}(\hat f_0^\eta,0)=\max(\Psi_{\mathrm{maxD}}(\hat f_0^\eta), \Psi_{\mathrm{curD}}(\hat f_0^\eta,0))\leq\max(\Psi_{\mathrm{maxD}}( f_0^\eta), \Psi_{\mathrm{curD}}(f_0^{\eta},0))=\Psi_{\mathrm{maxD}}(f_0^{\eta},0)$.
\end{itemize}
Since $\Psi(\hat f_0^\eta)\neq\Psi(f_0^\eta)$, one or more of the above weak inequalities ``$\leq$'' must be a strong inequality ``$<$'',  which means that $(\hat f_0^\eta,0)$ dominates $(f_0^\eta,0)$. The latter implies that $(f_0^\eta,0)$ cannot belong to $F(\eta+1,K)$.
Thus, we obtained a contradiction.  
\end{proof}

Note that the statement of Lemma~\ref{lem:shortened_f0} holds for 
the triplet score $(\Psi_{\mathrm{PeML}}, \Psi_{\mathrm{maxD}}, \Psi_{\mathrm{curD}})$ 
but does not hold for the pair score $(\Psi_{\mathrm{PeML}}, \Psi_{\mathrm{maxD}})$. 
That is, there exists a path $(f_0^\eta,0)$ Pareto-optimal with respect to $(\Psi_{\mathrm{PeML}}, \Psi_{\mathrm{maxD}})$ 
such that $f_0^{\eta}$ is not Pareto-optimal with respect to $(\Psi_{\mathrm{PeML}}, \Psi_{\mathrm{maxD}})$. 
Therefore, we use the triplet score rather than the pair score.

\begin{lemma}
\label{lem:shortened_f1_PsiPosit}
If a path $(f_0^\eta,1)\in F(\eta+1,K)$ and $\Psi_{\mathrm{curD}}(f_0^\eta,1)>0$, then $f_0^\eta\in F(\eta,K)$.  
\end{lemma}
\begin{proof}
Assume that there exists $(f_0^\eta,1)\in F(\eta+1,K)$ such that $f_0^\eta\notin F(\eta, K)$. Then, there exists a path $\hat f_0^\eta$ that dominates $f_0^\eta$, i.e., $\wt(\hat f_0^\eta)=\wt(f_0^\eta)$, the triplet score $\Psi(\hat f_0^\eta)\neq\Psi(f_0^\eta)$ and $\forall i\in\{\mathrm{PeML},\mathrm{maxD},\mathrm{curD}\}$ $\Psi_i(\hat f_0^{\eta})\leq\Psi_i(f_0^{\eta})$. It follows from the definition of $\Psi_{\mathrm{curD}}$ and condition $\Psi_{\mathrm{curD}}(f_0^\eta,1)>0$ that  $\Psi_{\mathrm{curD}}(f_0^\eta,1)= \max(0,\Psi_{\mathrm{curD}}(f_0^\eta)-\alpha(1-H_\eta))=\Psi_{\mathrm{curD}}(f_0^\eta)-\alpha(1-H_\eta)> 0$. Based on this and the definition of $\Psi$, we have:
\begin{itemize}
\item  $\Psi_{\mathrm{PeML}}(\hat f_0^\eta,1)=\Psi_{\mathrm{PeML}}(\hat f_0^\eta)\leq \Psi_{\mathrm{PeML}}(f_0^\eta)=\Psi_{\mathrm{PeML}}(f_0^\eta,1)$, 
\item $\Psi_{\mathrm{curD}}(\hat f_0^\eta,1)= \max(0,\Psi_{\mathrm{curD}}(\hat f_0^\eta)-\alpha(1-H_\eta))\leq \Psi_{\mathrm{curD}}(f_0^\eta)-\alpha(1-H_\eta)=\Psi_{\mathrm{curD}}(f_0^{\eta},1)$. 
\item $\Psi_{\mathrm{maxD}}(\hat f_0^\eta,1)=\Psi_{\mathrm{maxD}}(\hat f_0^\eta)\leq\Psi_{\mathrm{maxD}}( f_0^\eta)=\Psi_{\mathrm{maxD}}(f_0^{\eta},1)$.
\end{itemize}
Since $\Psi(\hat f_0^\eta)\neq\Psi(f_0^\eta)$, one or more of the above weak inequalities ``$\leq$'' must be a strong inequality ``$<$'',  which means that $(\hat f_0^\eta,1)$ dominates $(f_0^\eta,1)$. The latter implies that $(f_0^\eta,1)$ cannot belong to $F(\eta+1,K)$.
Thus, we obtained a contradiction.  
\end{proof}

\begin{lemma}
\label{lem:shortened_f1_PsiZero}
If a path $(f_0^\eta,1)\in F(\eta+1,K)$ and $\Psi_{\mathrm{curD}}(f_0^\eta,1)=0$, then $f_0^\eta\in F(\eta,K)$ or there exists path $\check f_0^\eta\in F(\eta,K)$ such that $\Psi(\check f_0^\eta,1)=\Psi( f_0^\eta,1)$. 
\end{lemma}

\begin{proof}
Assume that there exists $(f_0^\eta,1)\in F(\eta+1,K)$ such that $f_0^\eta\notin F(\eta, K)$ and $\nexists \check f_0^\eta\in F(\eta,K)$ such that $\Psi(\check f_0^\eta,1)=\Psi( f_0^\eta,1)$. Then, there exists a path $\hat f_0^\eta\in F(\eta,K)$ that dominates $f_0^\eta$ and $\Psi(\hat f_0^\eta,1)\neq\Psi(f_0^\eta,1)$. Similarly to the proof of Lemma~\ref{lem:shortened_f1_PsiPosit}, we obtain that $\Psi_{\mathrm{PeML}}(\hat f_0^\eta,1)\leq \Psi_{\mathrm{PeML}}(f_0^\eta,1 )$, $\Psi_{\mathrm{maxD}}(\hat f_0^\eta,1)\leq\Psi_{\mathrm{maxD}}(f_0^\eta, 1)$ and $\Psi_{\mathrm{curD}}(\hat f_0^\eta,1)=\Psi_{\mathrm{curD}}(f_0^\eta,1)=0$. One or both the weak inequalities must be a strong inequality, because otherwise $\Psi(\hat f_0^\eta,1)=(\Psi_{\mathrm{PeML}}(f_0^\eta,1 ), \Psi_{\mathrm{maxD}}(f_0^\eta,1 ), 0)=\Psi(f_0^\eta,1)$. 
This means that $(\hat f_0^\eta,1)$ dominates $(f_0^\eta,1)$. The latter implies that $(f_0^\eta,1)$ cannot belong to $F(\eta+1,K)$.
Thus, we obtained a contradiction.   
\end{proof}

The above lemmas consider the case of frozen path shortening. However, the case of frozen path extension is more relevant for designing new frozen sets. We further focus on the properties of extended frozen paths, particularly obtaining Pareto-optimal long frozen paths from Pareto-optimal short frozen paths. 
Here, we introduce set $\widetilde F(\eta,K)$ as any subset of $F(\eta,K)$ such that 
$$\{ \Psi(f_0^\eta) \;|\; f_0^\eta\in \widetilde F(\eta,K)\}= \{ \Psi(f_0^\eta) \;|\; f_0^\eta\in F(\eta,K)\}.$$ 
That is, set $\widetilde F(\eta,K)$ represents the scores of all solutions from the Pareto set $F(\eta,K)$. The set of such scores is known as the Pareto front. We further focus on constructing $\widetilde F(\eta,K)$. This approach guarantees to find at least one frozen path for every score from the Pareto front. Note that there might exist several possible subsets $\widetilde F(\eta,K)$ for a given Pareto set $F(\eta,K)$.  

\begin{proposition}
\label{prop:extend}
The set $\{\Psi(f_0^\eta)\;|\;f_0^{\eta}\in \widetilde F(\eta, K)\}$ is a subset of $\{\Psi(f_0^{\eta})\;|\; f_\eta\in \mathbf{s}_\eta,\; f_0^{\eta-1}\in \widetilde F(\eta-1, K-1+f_\eta)\}$.
\end{proposition}
\begin{proof}
The statement follows directly from Lemmas~\ref{lem:shortened_f0}--\ref{lem:shortened_f1_PsiZero} applied to all paths and constraint~\eqref{eq:constr}.  
\end{proof}

According to Proposition~\ref{prop:extend}, for $\mathbf{s}_\eta=\{0,1\}$, we can obtain set $\widetilde F(\eta,K)$ by taking the union of set $\widetilde F(\eta-1,K)$ with paths extended by $1$ and set $\widetilde F(\eta-1,K-1)$ with paths extended by $0$ and then eliminating dominated paths. For $\mathbf{s}_\eta=\{1\}$, set $\widetilde F(\eta,K)$ is constructed based on $\widetilde F(\eta-1,K)$. For  $\mathbf{s}_\eta=\{0\}$, set $\widetilde F(\eta,K)$ is constructed based on $\widetilde F(\eta-1,K-1)$.  

\begin{figure}
    \centering \includegraphics[width=0.3\textwidth]{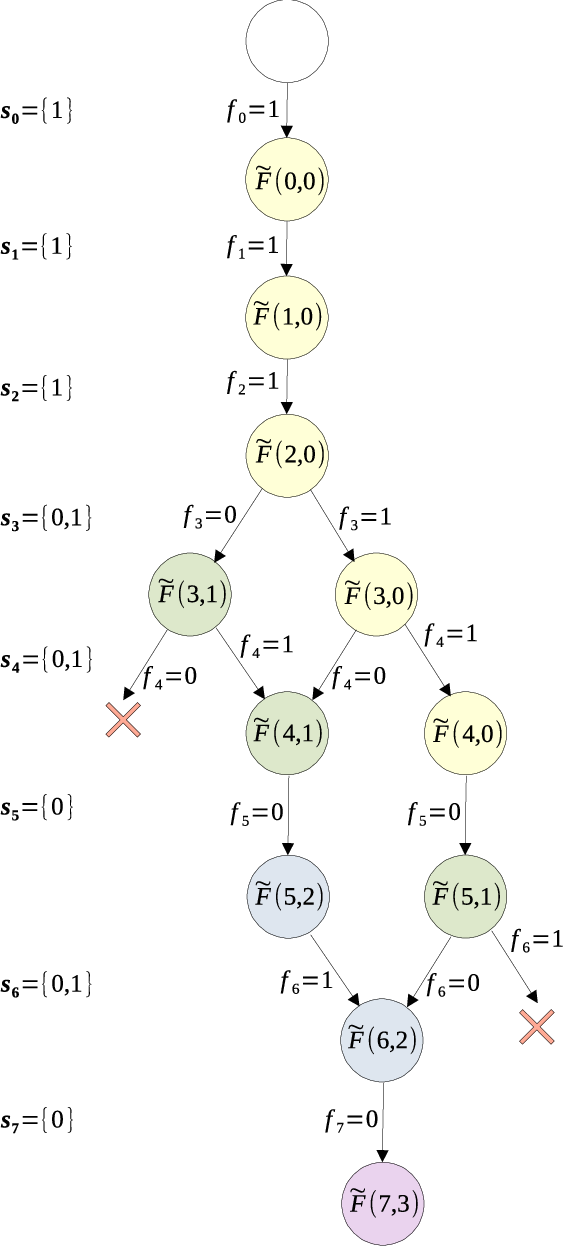} 
    \caption{Example for $N=8$ and $K=3$
    }
    \label{fig:graph}
\end{figure}

\begin{example}
Fig.~\ref{fig:graph} shows a directed acyclic graph (DAG) with $\widetilde F(\eta,\kappa)$ in its vertices for the case of $N=8$, target $K=3$ and $\mathbf{s}=\{\{1\},\{1\},\{1\},\{0,1\},\{0,1\},\{0\},\{0,1\},\{0\}\}$. The value of $\eta$ varies between $0$ and $N-1$. 
The number $\kappa$ of zero bits in a frozen path is between $0$ and $K$. A directed edge with $f_i=0$ or $f_i=1$ at the $i$-th level corresponds to a transition from $\widetilde F(\eta-1,\kappa-1)$ to $\widetilde F(\eta,\kappa)$ or to $\widetilde F(\eta,\kappa-1)$, respectively, $0\leq i < N$. Vertex $\widetilde F(\eta,\kappa)$ has $\widetilde F(\eta-1,\kappa)$, $\widetilde F(\eta-1,\kappa-1)$, or both as its immediate predecessors, illustrating that $\widetilde F(\eta,\kappa)$ is calculated based on $\widetilde F(\eta-1,\kappa)$, $\widetilde F(\eta-1,\kappa-1)$, or both, according to Proposition~\ref{prop:extend}. Thus, each vertex has an in-degree and an out-degree equal to either $1$ or $2$.
 
Paths in the DAG eventually terminate at the sink $\widetilde F(N-1=7,K=3)$. To obtain $\widetilde F(N-1=7,K=3)$, we need to traverse the entire graph, except for the fruitless paths. We refer to a path $f_0^\eta$ as fruitless if the path $f_0^\eta$ cannot be extended to include $N-K$ frozen and $K$ nonfrozen bits. Mathematically, this means that the following condition does not hold:   
$0\leq N-K-\wt(f_0^\eta)-|\{ i \;|\; \eta< i<N, \mathbf{s}_i=\{1\}\}|\leq |\{ i \;|\; \eta< i<N, \mathbf{s}_i=\{0,1\}\}|$. When all $\mathbf{s}_i=\{0,1\}$, this condition reduces to $0\leq N-K-\wt(f_0^\eta)\leq N-\eta-1 $, which is equivalent to 
$N-\eta-1\geq K-\kappa\geq 0$, since the number of nonfrozen bits in $f_0^\eta$ is $\kappa=\eta+1-\wt(f_0^\eta)$. Fruitless paths are indicated by orange crosses in Fig.~\ref{fig:graph}. According to Proposition~\ref{prop:extend}, we first construct $\widetilde F$ for $\kappa=0$, then for $\kappa=1$ and so on. Therefore, the vertices are colored depending on the value of $\kappa$ to indicate the order of traversal. Specifically, vertices $\widetilde F(\eta,\kappa=0)$, $\widetilde F(\eta,\kappa=1)$, $\widetilde F(\eta,\kappa=2)$ and $\widetilde F(\eta,\kappa=3)$ are colored in yellow, green, blue, and violet, respectively. Starting from the root, we first visit all yellow vertices, then all green vertices, blue vertices, and finally the violet sink vertex to obtain $\widetilde F(N-1=7,K=3)$.   
\end{example}

The most computationally intensive step in obtaining $\widetilde F(\eta,K)$ using Proposition~\ref{prop:extend} is path pruning after extension, that is, identification and elimination of dominated paths. To reduce the computational complexity of this step, we further show that certain subsets of paths do not contain dominated paths. 

\begin{lemma}
\label{lem:extend_f1}
The set $\{f_0^{\eta}\;|\; f_\eta=1,\; f_0^{\eta-1}\in \widetilde F(\eta-1, K),\; \Psi_{\mathrm{curD}}(f_0^\eta)>0\}$ does not contain a pair of paths such that one path dominates another path.
\end{lemma}
\begin{proof}
For $f_\eta=1$ and $\Psi_{\mathrm{curD}}(f_0^\eta)>0$, we have $\Psi(f_0^\eta)=\Psi(f_0^{\eta-1})-(0,0,\alpha(1-H_\eta))$. Thus, appending $f_\eta=1$ results in a score decrease by the same real-valued triplet $(0,0,\alpha(1-H_\eta))$ for all such paths, so the domination property of the paths is not affected.
\end{proof}

\begin{corollary}
\label{cor:extend_f1}
For any pair of paths $f_0^\eta, \hat f_0^\eta \in \{f_0^{\eta}\;|\; f_\eta=1,\; f_0^{\eta-1}\in \widetilde F(\eta-1, K)\}$ such that $\hat f_0^\eta$ dominates $f_0^\eta$, we have $\Psi_{\mathrm{curD}}(f_0^\eta)=\Psi_{\mathrm{curD}}(\hat f_0^\eta)=0$.
\end{corollary}
\begin{proof}
We prove that $\hat f_0^\eta$ cannot dominate $f_0^\eta$ in cases other than $\Psi_{\mathrm{curD}}(f_0^\eta)=\Psi_{\mathrm{curD}}(\hat f_0^\eta)=0$. Note that $\Psi_{\mathrm{curD}}$ is nonnegative. 

Case $\Psi_{\mathrm{curD}}(f_0^\eta)>0$ and $\Psi_{\mathrm{curD}}(\hat f_0^\eta)>0$: According to Lemma~\ref{lem:extend_f1}, $\hat f_0^\eta$ cannot dominate $f_0^\eta$.  

Case $\Psi_{\mathrm{curD}}(f_0^\eta)=0$ and $\Psi_{\mathrm{curD}}(\hat f_0^\eta)>0$: Since $\Psi_{\mathrm{curD}}(\hat f_0^\eta)>\Psi_{\mathrm{curD}}(f_0^\eta)$, $\hat f_0^\eta$ cannot dominate $f_0^\eta$.  

Case $\Psi_{\mathrm{curD}}(f_0^\eta)>0$ and $\Psi_{\mathrm{curD}}(\hat f_0^\eta)=0$: Assume that $\hat f_0^\eta$ dominates $f_0^\eta$. Then, $\Psi_{\mathrm{PeML}}(f_0^\eta)\geq\Psi_{\mathrm{PeML}}(\hat f_0^\eta)$ and $\Psi_{\mathrm{maxD}}(f_0^\eta)\geq\Psi_{\mathrm{maxD}}(\hat f_0^\eta)$. Since appending $f_\eta=1$ does not affect $\Psi_{\mathrm{PeML}}$ and $\Psi_{\mathrm{maxD}}$, we have $\Psi_{\mathrm{PeML}}(f_0^{\eta-1})\geq\Psi_{\mathrm{PeML}}(\hat f_0^{\eta-1})$ and $\Psi_{\mathrm{maxD}}(f_0^{\eta-1})\geq\Psi_{\mathrm{maxD}}(\hat f_0^{\eta-1})$. 
Due to $\Psi_{\mathrm{curD}}(f_0^\eta)>\Psi_{\mathrm{curD}}(\hat f_0^\eta)$ and the definition of $\Psi_{\mathrm{curD}}$, we have $\Psi_{\mathrm{curD}}(f_0^{\eta-1})>\Psi_{\mathrm{curD}}(\hat f_0^{\eta-1})$. This implies that $\hat f_0^{\eta-1}$ dominates $f_0^{\eta-1}$. Therefore, $f_0^{\eta-1}$ cannot be Pareto-optimal and cannot belong to $\widetilde F(\eta-1,K)$. Thus, we obtained a contradiction.  
\end{proof}

\begin{lemma}
\label{lem:extend_f0}  
The set $\{f_0^{\eta}\;|\; f_\eta=0,\; f_0^{\eta-1}\in \widetilde F(\eta-1, K-1),\; \Psi_{\mathrm{maxD}}(f_0^\eta)>\Psi_{\mathrm{curD}}(f_0^\eta)\}$ does not contain a pair of paths such that one path dominates another.
\end{lemma}
\begin{proof}
For $f_\eta=0$ and $\Psi_{\mathrm{maxD}}(f_0^\eta)>\Psi_{\mathrm{curD}}(f_0^{\eta})$, we have $\Psi(f_0^\eta)=\Psi(f_0^{\eta-1})\left(\begin{smallmatrix}2&0&0\\0&1&0\\0&0&1\end{smallmatrix}\right)+(p_\eta, 0,H_{\eta})$. Thus, appending $f_\eta=0$ results in a score increase by the same real-valued triplet $(p_\eta, 0,H_{\eta})$ for all such paths, so the domination property of the paths is not affected. 
\end{proof}

\begin{corollary}
\label{cor:extend_f0}
For any pair of paths $f_0^\eta, \hat f_0^\eta \in \{f_0^{\eta}\;|\; f_\eta=0,\; f_0^{\eta-1}\in \widetilde F(\eta-1, K-1)\}$ such that $\hat f_0^\eta$ dominates $f_0^\eta$, we have $\Psi_{\mathrm{maxD}}(f_0^\eta)=\Psi_{\mathrm{curD}}(f_0^\eta)$.
\end{corollary}
\begin{proof}
Note that $\Psi_{\mathrm{curD}}$ is nonnegative and $\Psi_{\mathrm{maxD}}\geq \Psi_{\mathrm{curD}}$. We prove that $\hat f_0^\eta$ cannot dominate $f_0^\eta$ in the case  $\Psi_{\mathrm{maxD}}(f_0^\eta)>\Psi_{\mathrm{curD}}(f_0^\eta)$. 

Assume that $\Psi_{\mathrm{maxD}}(f_0^\eta)>\Psi_{\mathrm{curD}}(f_0^\eta)$. If $\Psi_{\mathrm{maxD}}(\hat f_0^\eta)>\Psi_{\mathrm{curD}}(\hat f_0^\eta)$, then $\hat f_0^{\eta}$ cannot dominate $f_0^{\eta}$ according to Lemma~\ref{lem:extend_f0}. We further assume that $\Psi_{\mathrm{maxD}}(\hat f_0^\eta)=\Psi_{\mathrm{curD}}(\hat f_0^\eta)$. Due to the definition of $\Psi$ and $\hat f_0^{\eta}$ dominating $f_0^{\eta}$, we have:
\begin{itemize}
\item $\Psi_{\mathrm{PeML}}(\hat f_0^{\eta-1})=(\Psi_{\mathrm{PeML}}(\hat f_0^{\eta})-p_\eta)/2\leq (\Psi_{\mathrm{PeML}}( f_0^{\eta})-p_\eta)/2=\Psi_{\mathrm{PeML}}(f_0^{\eta-1})$.
\item $\Psi_{\mathrm{curD}}(\hat f_0^{\eta-1})=\Psi_{\mathrm{curD}}(\hat f_0^{\eta})-H_\eta\leq \Psi_{\mathrm{curD}}( f_0^{\eta})-H_\eta=\Psi_{\mathrm{curD}}(f_0^{\eta-1})$.
\item $\Psi_{\mathrm{maxD}}(\hat f_0^{\eta-1})\leq \Psi_{\mathrm{maxD}}(\hat f_0^{\eta})=\Psi_{\mathrm{curD}}(\hat f_0^{\eta})\leq \Psi_{\mathrm{curD}}( f_0^{\eta})<\Psi_{\mathrm{maxD}}( f_0^{\eta})=\Psi_{\mathrm{maxD}}( f_0^{\eta-1})$. 
\end{itemize}
Therefore, $\hat f_0^{\eta-1}$ dominates $f_0^{\eta-1}$. Consequently, $f_0^{\eta-1}$ cannot be Pareto-optimal and cannot belong to $\widetilde F(\eta-1,K-1)$. Thus, we obtained a contradiction.
\end{proof}

Proposition~\ref{prop:extend} and Corollaries~\ref{cor:extend_f1}--\ref{cor:extend_f0} pave the way to an efficient computation of $\widetilde F(\eta,K)$. It can be seen from Corollaries~\ref{cor:extend_f1}--\ref{cor:extend_f0} that it suffices to check only a minor portion of the paths for domination by other paths after extension by the $\eta$-th element when $|\mathbf{s}_{\eta}|=1$. When $|\mathbf{s}_{\eta}|=2$, we additionally need to check for domination path pairs extended by different values of the $\eta$-th element, i.e., check if $(f_0^{\eta-1},1)$ dominates or is dominated by $(\hat f_0^{\eta-1},0)$, where $f_0^{\eta-1}\in\widetilde F(\eta-1,K)$ and $\hat f_0^{\eta-1}\in\widetilde F(\eta-1,K-1)$.   

The set $\widetilde F(\eta,K)$ includes frozen paths with all trade-offs between $\Psi_{\mathrm{PeML}}$ and $\Psi_{\mathrm{maxD}}$. Practical applications require codes that could be efficiently decoded with moderate complexity. Therefore, we propose limiting the value of $\Psi_{\mathrm{maxD}}$ during frozen set design. Additionally, we consider limiting the value of $\Psi_{\mathrm{PeML}}$ to ensure sufficient error correction capability. We define $\widetilde F_T(\eta,K)\triangleq\{ f_0^{\eta}\in \widetilde F(\eta,K) \;|\;   \Psi_{\mathrm{PeML}}(f_0^{\eta})\leq T_{\mathrm{PeML}}, \Psi_{\mathrm{maxD}}(f_0^{\eta})\leq T_{\mathrm{maxD}}\}$.    

\begin{corollary}
\label{cor:extend_T}
Given thresholds $T_{\mathrm{PeML}}$ and $T_{\mathrm{maxD}}$, the set $\{ \Psi(f_0^{\eta}) \;|\; f_0^{\eta}\in \widetilde F_T(\eta,K)\}$ is a subset of 
$\{ \Psi(f_0^\eta) \;|\; f_\eta\in \mathbf{s}_\eta,\; f_0^{\eta-1}\in \widetilde F_T(\eta-1, K-1+f_\eta),  \Psi_{\mathrm{PeML}}(f_0^{\eta})\leq T_{\mathrm{PeML}}, \Psi_{\mathrm{maxD}}(f_0^{\eta})\leq T_{\mathrm{maxD}}\}.$ 
\end{corollary}
\begin{proof}
The statement directly follows from Proposition~\ref{prop:extend}, the definition of $\widetilde F_T(\eta,K)$, and the weakly increasing property of the score: $\Psi_{\mathrm{PeML}}(f_0^{\eta})\geq \Psi_{\mathrm{PeML}}(f_0^{\eta-1})$ and $\Psi_{\mathrm{maxD}}(f_0^{\eta})\geq \Psi_{\mathrm{maxD}}(f_0^{\eta-1})$ for any path $f_0^{\eta}$.  
\end{proof}

The generalization of Corollaries~\ref{cor:extend_f1}--\ref{cor:extend_f0} to the case of $\widetilde F_{T}$ with $T_{\mathrm{PeML}}$ and $T_{\mathrm{maxD}}$ is straightforward. 

\subsection{Algorithm}
\label{sML-D-Algorithm}

\begin{algorithm} 
\caption{Construct Pareto-optimal frozen sets}
\label{alg:ML_D_Alg}
\begin{algorithmic}[1]
\STATE $\mA^{\mathrm{fix}}\leftarrow \{i\in [N]\;|\; \mathbf{s}_i=\{0\}\}$
\STATE $\mA^{\mathrm{all}}\leftarrow \{i\in [N]\;|\; \mathbf{s}_i\in\{\{0\},\{0,1\}\}\}$
\STATE $\mathbf{F}_{i}\leftarrow \{( \emptyset, (0,0,0) )\}$, $0\leq i \leq |\mA^{\mathrm{all}}|-K$ 
\IF{$|\mA^{\mathrm{fix}}|>0$}
\STATE $j'\leftarrow \min\{ j\,|\, \mA^{\mathrm{all}}_j\in\mA^{\mathrm{fix}}\}$ 
\STATE $\mathbf{F}_{i}\leftarrow \emptyset$, $j'\leq i\leq |\mA^{\mathrm{all}}|-K$ 
\ENDIF
    \FOR {$\kappa=1,\dots,K$}
        \FOR {$i=0,\dots,|\mA^{\mathrm{all}}|-K$}
            \STATE $j\leftarrow i+\kappa$\;
            \STATE $W \leftarrow \emptyset$\;
            \IF {$K-\kappa\geq|\mA^{\mathrm{fix}}\setminus\{0,\dots,\mA^{\mathrm{all}}_j\}|$}
            \STATE $W\leftarrow W\cup AppendNonFroz(\mathbf{F}_{i},T_{\mathrm{PeML}}, T_{\mathrm{maxD}})$\;
            \ENDIF
            \IF{$i\neq 0$ \AND $\mathbf{F}_{i-1}\neq \emptyset$ \AND $\mA^{\mathrm{all}}_j\notin \mA^{\mathrm{fix}}$ \AND ${K-\kappa\leq|\mA^{\mathrm{all}}\setminus\{0,\dots,\mA^{\mathrm{all}}_j\}|}$}
            \STATE $W\leftarrow W\cup AppendFrozen(\mathbf{F}_{i-1})$
            \ENDIF
            \IF {$W=\emptyset$}
            \STATE $\mathbf{F}_i\leftarrow\emptyset$\;
            \ELSE
            \FOR {$\eta=\mA^{\mathrm{all}}_j+1,\dots,\mA^{\mathrm{all}}_{j+1}-1$}
            \STATE $W\leftarrow AppendFrozen(W)$
            \ENDFOR
            \STATE $\mathbf{F}_i\leftarrow Pareto3(W)$
            \ENDIF
        \ENDFOR
    \ENDFOR
    \RETURN $Pareto2(\mathbf{F}_{|\mA^{\mathrm{all}}|-K})$
\end{algorithmic}
\end{algorithm}
\begin{algorithm}
\caption{The helper functions required by Algorithm~\ref{alg:ML_D_Alg}}
\label{alg:helper}
\textbf{AppendNonFroz}($\mathbf{F},T_{\mathrm{PeML}},T_{\mathrm{maxD}}$)
\begin{algorithmic}[1]
\STATE $W\leftarrow\emptyset$
\FOR {$(f_0^{\eta-1},\psi)\in\mathbf{F}$}
    \STATE $f_{\eta}\leftarrow 0$
    \STATE $\psi_{\mathrm{PeML}}\leftarrow 2\psi_{\mathrm{PeML}}+p_\eta$
    \IF {$\psi_{\mathrm{PeML}}>T_{\mathrm{PeML}}$}
       \STATE continue
    \ENDIF
    \STATE $\psi_{\mathrm{curD}}\leftarrow \psi_{\mathrm{curD}}+H_\eta$
    \STATE $\psi_{\mathrm{maxD}}\leftarrow \max(\psi_{\mathrm{maxD}},\psi_{\mathrm{curD}})$
    \IF {$\psi_{\mathrm{maxD}}>T_{\mathrm{maxD}}$}
       \STATE continue
    \ENDIF
    \STATE $W\leftarrow W\cup \{(f_0^\eta,\psi)\}$
\ENDFOR
\RETURN $W$
\end{algorithmic}
\textbf{AppendFrozen}($\mathbf{F}$)
\begin{algorithmic}[1]
\STATE $W\leftarrow\emptyset$
\FOR {$(f_0^{\eta-1},\psi)\in\mathbf{F}$}
    \STATE $f_\eta\leftarrow 1$
    \STATE $\psi_{\mathrm{curD}}\leftarrow \max(\psi_{\mathrm{curD}}-\alpha(1-H_\eta),0)$
\STATE $W\leftarrow W\cup \{(f_0^\eta,\psi)\}$ 
\ENDFOR
\RETURN $W$
\end{algorithmic}
\end{algorithm} 

In this section, we summarize the proposed approach for designing Pareto-optimal frozen sets. 
Algorithm~\ref{alg:ML_D_Alg}  constructs the constrained set $\widetilde F_T(N-1,K)$ using Corollary~\ref{cor:extend_T}. The unconstrained set $\widetilde F(N-1,K)$
can be obtained by setting $T_{\mathrm{PeML}}$ and $T_{\mathrm{maxD}}$ to infinity. 

In lines 1 and 2, we convert $\mathbf{s}_0^{N-1}$ in set $\mA^{\mathrm{fix}}$, consisting of always nonfrozen bit indices, and set $\mA^{\mathrm{all}}$, consisting of bit indices that might be frozen or nonfrozen. Consequently, always frozen bit indices belong to $[N]\setminus\mA^{\mathrm{all}}$. In line 3, we create sets $\mathbf{F}_{0},\dots,\mathbf{F}_{|\mA^{\mathrm{all}}|-K}$ to store $\widetilde F_T(\eta\leq N,\kappa\leq K)$, where the value of $\eta$ is defined by the index of $\mathbf{F}$. $\mathbf{F}_{i}$ stores $\widetilde F_T(\eta,\kappa)$ with the corresponding values of the multi-objective function $\Psi$.
Each 
$\mathbf{F}_{i}$ is initialized by a path of zero length, denoted by $\emptyset$, with its score $(0,0,0)$. In lines 4--7, we check if there are any always nonfrozen bits among the first $|\mA^{\mathrm{all}}|-K+1$ elements of $\mA^{\mathrm{all}}$ and disable $\mathbf{F}_i$ that cannot include these always nonfrozen bits. Specifically, we identify the first always nonfrozen bit index $\mA^{\mathrm{all}}_{j'}\in\mA^{\mathrm{fix}}$ and then disable $\mathbf{F}_{j'},\dots,\mathbf{F}_{|\mA^{\mathrm{all}}|-K}$ in line 6. 
In lines 8--27, we iteratively extend the length of Pareto-optimal frozen paths from $0$ to $N$. At each iteration of the outer \textbf{for} loop, we increment the number of nonfrozen bits $\kappa$ in the paths. At the $i$-th iteration of the inner \textbf{for} loop, we update $\mathbf{F}_i$ using Proposition~\ref{prop:extend}, Lemmas~\ref{lem:extend_f1}--\ref{lem:extend_f0} and Corollary~\ref{cor:extend_T} in lines 10--25. In line 13, $\mathbf{F}_{i}$ contains $\widetilde F_T(\mA^{\mathrm{all}}_j-1,\kappa-1)$ with the corresponding scores. Line 13 is executed only if appending a nonfrozen bit to paths from $\widetilde F_T(\mA^{\mathrm{all}}_j-1,\kappa-1)$ does not result in fruitless paths, which is checked in line 12. Function $AppendNonFroz$ extends each path stored in $\mathbf{F}_{i}$ by a nonfrozen bit and updates its score. Paths violating threshold $T_{\mathrm{PeML}}$ or $T_{\mathrm{maxD}}$ are eliminated. 
In lines 15--17, $\mathbf{F}_{i-1}$ contains $\widetilde F_T(\mA^{\mathrm{all}}_j-1,\kappa)$ with the corresponding scores.
Line 15 checks (i) if $\widetilde F_T(\mA^{\mathrm{all}}_j-1,\kappa)$ is a non-empty set of paths, (ii) if freezing the $\mA^{\mathrm{all}}_j$-th bit does not contradict to  $\mathbf{s}_{\mA^{\mathrm{all}}_j}$, and (iii) if appending a frozen bit to paths from $\widetilde F_T(\mA^{\mathrm{all}}_j-1,\kappa)$ does not result in fruitless paths.
Function $AppendFrozen$ extends paths from a given set by a frozen bit and updates the corresponding scores. In lines 21--23, we append $\mA^{\mathrm{all}}_{j+1}-\mA^{\mathrm{all}}_{j}-1$ frozen bits to paths stored in $W$. In line 24, function $Pareto3$ eliminates dominated paths with respect to the three-objective $\Psi$ to yield a set of Pareto-optimal paths. After executing line 24, $\mathbf{F}_i$ contains only Pareto-optimal paths with their scores. Specifically, $\mathbf{F}_i$ contains $\widetilde F_T(\mA^{\mathrm{all}}_{j+1}-1,\kappa)$. 

After performing iterations over all values of $\kappa$ and $i$, Algorithm~\ref{alg:ML_D_Alg} produces $\mathbf{F}_{|\mA^{\mathrm{all}}|-K}$ containing $\widetilde F_T(N-1,K)$, which is the set of Pareto-optimal frozen sets with respect to the three-objective $\Psi=(\Psi_{\mathrm{PeML}}, \Psi_{\mathrm{maxD}}, \Psi_{\mathrm{curD}})$. Function $Pareto2$ in line 28 eliminates dominated frozen sets with respect to the dual objective $(\Psi_{\mathrm{PeML}}, \Psi_{\mathrm{maxD}})$ to yield a desirable set of Pareto-optimal frozen sets.  

Function $AppendNonFroz$ in Algorithm~\ref{alg:helper} appends a nonfrozen bit $f_\eta=0$ to every path $f_0^{\eta-1}$ from a given set $\mathbf{F}$ in line 3. The score $\psi$ of $f_0^{\eta-1}$ is transformed into the score of $f_0^{\eta}$ by increasing $\psi_{\mathrm{PeML}}$ using Eq.~\eqref{eq:PeMLrecurs}, $\psi_{\mathrm{curD}}$ using Eq.~\eqref{eq:Dint}, and whenever $\psi_{\mathrm{curD}}$ exceeds $\psi_{\mathrm{maxD}}$, the latter is updated accordingly. If $\psi_{\mathrm{PeML}}$ exceeds the threshold $T_{\mathrm{PeML}}$ or $\psi_{\mathrm{maxD}}$ exceeds the threshold $T_{\mathrm{maxD}}$, then the path $f_0^{\eta}$ dismissed. Otherwise, $f_0^{\eta}$ with its score is appended to the resulting set $W$.

Function $AppendFrozen$ in Algorithm~\ref{alg:ML_D_Alg} appends a frozen bit $f_\eta=1$ to every path $f_0^{\eta-1}$ from a given set $\mathbf{F}$. The score $\psi$ of $f_0^{\eta-1}$ is transformed into the score of $f_0^{\eta}$ by decreasing $\psi_{\mathrm{curD}}$ using Eq.~\eqref{eq:Dint}. A comparison with the thresholds $T_{\mathrm{PeML}}$ and $T_{\mathrm{maxD}}$ is not required since the score cannot increase while appending frozen bits.

\subsection{Complexity Analysis}
\label{sComplAnalysis}

This section analyzes the computational efficiency of Algorithm~\ref{alg:ML_D_Alg}. We estimate the number of elementary operations on real numbers, such as comparisons, additions, and multiplications. This estimate is known as the time complexity. Additionally, we provide an estimate for the space complexity, which is the amount of required memory. 

The number of iterations in Algorithm~\ref{alg:ML_D_Alg} depends on $N$, $K$ and $\mathbf{s}_0^{N-1}$.
The outer and inner \textbf{for} loops iterate over $K$ and $|\mA^{\mathrm{all}}|-K+1$ elements, respectively, where $|\mA^{\mathrm{all}}|$ is the number of bits that might be nonfrozen, i.e., $N$ minus the number of always frozen bits.
Accordingly, functions $AppendNonFroz$, and $Pareto3$ are executed at most $K (|\mA^{\mathrm{all}}|-K+1)$ times. Function $AppendFrozen$ is executed at most $(N-|\mA^{\mathrm{fix}}|) (|\mA^{\mathrm{all}}|-K+1)$ times, where $|\mA^{\mathrm{fix}}|$ is the number of always nonfrozen bits. We further analyze the complexities of functions $AppendNonFroz$, $AppendFrozen$ and $Pareto3$. 

The complexities of functions $AppendNonFroz$ and $AppendFrozen$ scale linearly with the size of input $\mathbf{F}$ because each $(f_0^{\eta-1},\psi)\in \mathbf{F}$ is processed independently. Processing of $(f_0^{\eta-1},\psi)$ by $AppendNonFroz$ involves $1$ multiplication, $2$ additions, and $3$ comparisons. 
Processing of $(f_0^{\eta-1},\psi)$ by $AppendFrozen$ involves $1$ multiplication, $2$ additions (subtractions), and $1$ comparison. Thus, $AppendNonFroz$ and $AppendFrozen$ require up to $6$ elementary operations on real numbers for every path from $\mathbf{F}$. Then, the overall time complexity of $AppendNonFroz$ and $AppendFrozen$ over all iterations of the nested \textbf{for} loop is  $6\cdot\mathrm{average}(|\mathbf{F}_i|)(N+K-|\mA^{\mathrm{fix}}|)(|\mA^{\mathrm{all}}|-K+1)$, where $\mathrm{average}(|\mathbf{F}_i|)$ is the average cardinality of $\mathbf{F}_i$. 

The time complexity of function $Pareto3$ (line 24 of Algorithm~\ref{alg:ML_D_Alg}) scales log-linearly with the cardinality of its input. In particular, function $Pareto3$ implemented using Kung’s algorithm requires approximately $2.5 |W|\log_2 (|W|)$ comparisons. 
Note that $|W|$ is upper bounded by $|\widetilde F_T(\mA^{\mathrm{all}}_j-1,\kappa)|+|\widetilde F_T(\mA^{\mathrm{all}}_j-1,\kappa-1)|$, since $\mathbf{F}_{i-1}$ stores $\widetilde F_T(\mA^{\mathrm{all}}_j-1,\kappa)$ and $\mathbf{F}_{i}$ stores $\widetilde F_T(\mA^{\mathrm{all}}_j-1,\kappa-1)$ before executing line 24. $|W|$ can be estimated as $2\cdot\mathrm{average}(|\mathbf{F}_i|)$.  Thus, the overall time complexity of function $Pareto3$ over all iterations of the nested \textbf{for} loop is $2.5\cdot 2\cdot\mathrm{average}(|\mathbf{F}_i|)\cdot\log_2 (2\cdot\mathrm{average}(|\mathbf{F}_i|))K (|\mA^{\mathrm{all}}|-K+1)$. 

By summing the complexity expressions for $AppendNonFroz$, $AppendFrozen$, and $Pareto3$, we obtain that the overall time complexity of Algorithm~\ref{alg:ML_D_Alg} is estimated as $ (|\mA^{\mathrm{all}}|-K+1)\mathrm{average}(|\mathbf{F}_i|)(6 (N+K-|\mA^{\mathrm{fix}}|) +5 K \log_2(2\cdot\mathrm{average}(|\mathbf{F}_i|)))$ elementary operations. 
By substituting $\mA^{\mathrm{fix}}=\emptyset$ and $\mA^{\mathrm{all}}=[N]$, we obtain that the time complexity is upper bounded by $(N-K+1) \mathrm{average}(|\mathbf{F}_i|) (6 (N+K) +5 K  \log_2(2\cdot\mathrm{average}(|\mathbf{F}_i|)))$. 
Table~\ref{tab:compl} in Section~\ref{sNumerical} shows numerical values of $|\mathbf{F}_i|$. 

The space complexity of Algorithm~\ref{alg:ML_D_Alg} is given by the maximum amount of memory required to store sets $\mathbf{F}_0,\dots,\mathbf{F}_{|\mA^{\mathrm{all}}|-K}$. 
Each set consists of binary paths and their scores, where each score includes three real numbers. Each path can be stored as a binary vector of length up to $|\mA^{\mathrm{all}}\setminus\mA^{\mathrm{fix}}|$ because all bits in $[N]\setminus\mA^{\mathrm{all}}$ are always frozen, and all bits in $\mA^{\mathrm{fix}}$ are always nonfrozen. Thus, only bits in $\mA^{\mathrm{all}}\setminus\mA^{\mathrm{fix}}$ are flexible and need to be stored for every path. Therefore, the space complexity of Algorithm~\ref{alg:ML_D_Alg} can be estimated as $(|\mA^{\mathrm{all}}\setminus\mA^{\mathrm{fix}}|+3Y)\cdot \max\left(\sum_{i=0}^{|\mA^{\mathrm{all}}|-K}|\mathbf{F}_i|\right)$ bits, where $Y$ is the number of bits required to store a real number, e.g., $32$ or $64$ bits. 
The numerical values of $\max\left(\sum_{i=0}^{|\mA^{\mathrm{all}}|-K}|\mathbf{F}_i|\right)$ and the overall space complexity are provided in Table~\ref{tab:compl}. 

\section{Numerical Results}

\label{sNumerical}

This section presents a numerical evaluation of the proposed frozen set design approach and provides a comparison with the state-of-the-art for the AWGN channel with BPSK modulation.

\subsection{Sensitivity to ML Decoding Bound Parameters: Weight Distribution and SNR}

Our Algorithm~\ref{alg:ML_D_Alg} estimates the ML performance using the approximate union bound, defined in Eq.~\eqref{eq:aprUnion}, based on the truncated union bound (TUB), defined in Eq.~\eqref{eq:union}. The main advantage of TUB is its low computational complexity, assuming that a code weight distribution is available; however, TUB is loose. In this section, we employ the tight tangential-sphere bound (TSB) \cite{poltyrev1994bounds} to evaluate the frozen sets returned by Algorithm~\ref{alg:ML_D_Alg}. That is, the TUB is used as the first optimization objective during the Pareto-optimal frozen set design, and then the TSB is used to calculate the approximate ML decoding error probability for already constructed frozen sets. We use these TSB results to illustrate the ML performance of our Pareto-optimal frozen sets and explore their sensitivity to the weight distribution coefficient number and $E_b/N_0$. 

\begin{figure}
    \centering \includegraphics[width=0.5\textwidth]{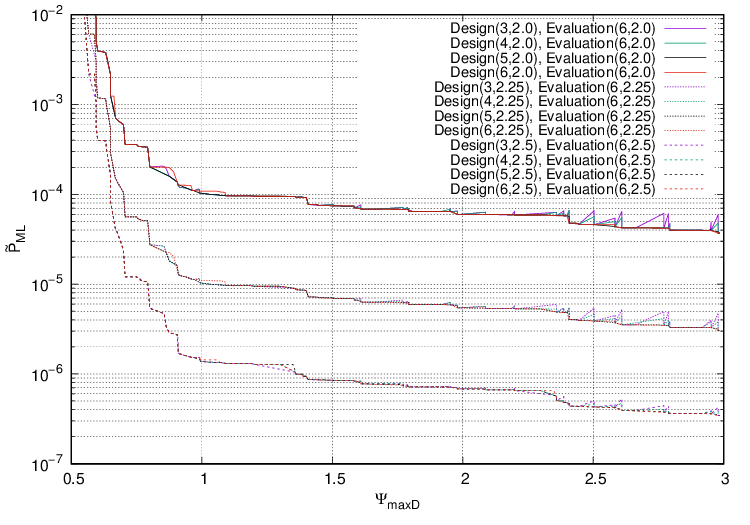} 
    \caption{Sensitivity of the Pareto-optimal frozen sets to the number of weight distribution coefficients
    }
    \label{fig:numOfCoeff_EbN0}
\end{figure}

TUB and TSB are parameterized by the weight distribution coefficients and $E_b/N_0$. 
Fig.~\ref{fig:numOfCoeff_EbN0} illustrates how the number of weight distribution coefficients and $E_b/N_0$ affect the TSB value (the approximate ML decoding error probability) for the $(N=512,K=256)$ Pareto-optimal frozen sets depending on the near ML decoding complexity characterized by $\Psi_{\mathrm{maxD}}$. 
The label \textbf{Design$\mathbf{(c, v)}$, Evaluation$\mathbf{(\hat c, \hat v)}$} means that $c\cdot 2^l$ weight distribution coefficients were used in TUB at $E_b/N_0=v$ dB during frozen set design, and $\hat c\cdot 2^l$ weight distribution coefficients were used in TSB at $E_b/N_0=\hat v$ dB during frozen set evaluation, where $l\triangleq \min_{i\in R}\wt(i)$, and $R$ is the set of $K$ most reliable bit-channel indices. Consequently, $2^l$ is the minimum distance of a polar code with the frozen set $[N]\setminus R$ and all frozen bits are set to zero. 
The lower the values of $c$ and $c'$, the less weight distribution coefficients should be processed and consequently lower the computational complexity.
The frozen set design parameters have the following values: $(N,K)=(512,256)$, $c\in\{3,4,5,6\}$, $\hat c=6$, and $E_b/N_0$ $v,\hat v\in \{2.0,2.25,2.5\}$.
It can be seen that for $E_b/N_0=2.5$, the curves for all $c$ almost coincide, meaning that the choice of $c$ has a minor influence on the resulting Pareto front at high $E_b/N_0$. This is because at high $E_b/N_0$, the ML performance of error-correcting codes is dominated by the number of minimum weight codewords \cite[Section 6.2.1]{barry2004digital}. At $E_b/N_0\in\{2.0,2.25\}$ dB, the gaps between the curves for different $c$ are noticeable. Specifically, there are several frozen sets with substantially inferior performance. The number of such inferior frozen sets increases with decreasing $c$. This makes $c\in\{3,4\}$ unsuitable for the frozen set design. Therefore, we further focus on $c\in\{5,6\}$.
We use $c=5$ rather than $c=6$ because the time complexity of calculating TUB and TSB increases with the number of weight distribution coefficients, defined by $c$. 

\begin{figure}
    \centering \includegraphics[width=0.5\textwidth]{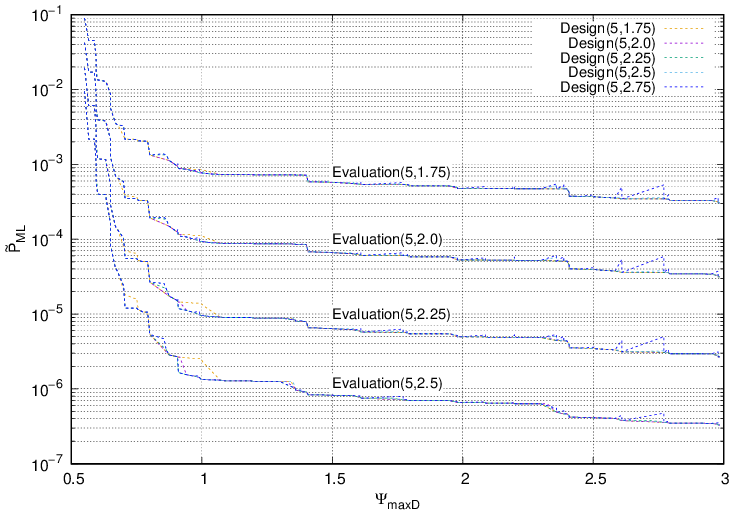} 
    \caption{Sensitivity of the Pareto-optimal frozen sets to $E_b/N_0$  
    }
    \label{fig:EbN0}
\end{figure}

We further investigate how the Pareto-optimal frozen sets designed for one $E_b/N_0$ perform at other $E_b/N_0$. Fig.~\ref{fig:numOfCoeff_EbN0} illustrates this for $E_b/N_0\in\{1.75,2.0,2.25,2.5,2.75\}$ and $c=\hat c=5$. It can be seen that the frozen sets designed for $E_b/N_0\in\{2.0,2.25,2.5\}$ perform at other $E_b/N_0$ as well as the frozen sets designed for these $E_b/N_0$. In contrast, frozen sets designed for $E_b/N_0=1.75$ are inferior at  $E_b/N_0>2$ dB for $\Psi_{\mathrm{maxD}}\approx 1$, and frozen sets designed for $E_b/N_0=2.75$ are inferior at  $E_b/N_0\leq 2.5$ dB for $\Psi_{\mathrm{maxD}}\approx 2.7$. 

Thus, we conclude that the proposed frozen set design approach with parameters $c=5$ and $E_b/N_0\in \{2.0, 2.25, 2.5\}$ dB provides better performance-complexity tradeoffs than with other parameter values. We further use $c=5$ and $E_b/N_0=2.0$ dB.  

\subsection{Sensitivity to Comparison Precision Threshold}

\begin{figure}
    \centering \includegraphics[width=0.5\textwidth]{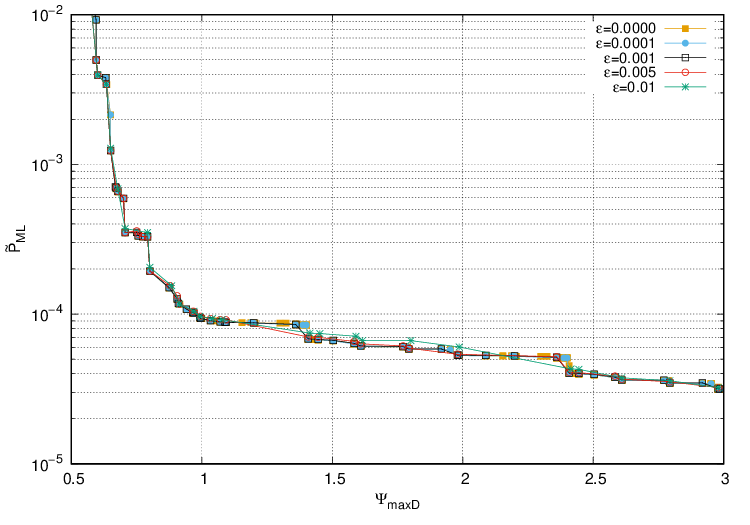} 
    \caption{Sensitivity of the Pareto-optimal frozen sets to the precision threshold for Design(5,2.0) and Evaluation(5,2.0)
    }
    \label{fig:precision}
\end{figure}

Algorithm~\ref{alg:ML_D_Alg} returns many Pareto-optimal frozen sets with similar scores. For example, it returns $180$ frozen sets for $c=5$,  $E_b/N_0=2.0$ dB and $\Psi_{\mathrm{maxD}}$ up to $T_{\mathrm{maxD}}=3.0$. Code design for SCL decoding does not require so many Pareto-optimal frozen sets. We reduce the number of generated frozen sets and consequently the computational complexity by comparing the frozen path scores with a certain precision, where the score comparison is performed to identify dominated frozen paths in the function $Pareto$ of Algorithm~\ref{alg:ML_D_Alg}. The frozen set comparison is based on the dominance relation. We replace the strict dominance relation by its relaxed version: 
\begin{itemize}
\item The strict dominance relation:  a path $f_0^\eta$ is dominated by a path $\hat f_0^\eta$ if  $\Psi_{i}(f_0^\eta)\geq\Psi_{i}(\hat f_0^\eta)$ for all $i\in\{\mathrm{PeML},\mathrm{maxD},\mathrm{curD}\}$.
\item
The relaxed dominance relation: a path $f_0^\eta$ is dominated by a path $\hat f_0^\eta$ if  $(1+\varepsilon)\Psi_{i}(f_0^\eta)\geq\Psi_{i}(\hat f_0^\eta)$ for all $i\in\{\mathrm{PeML},\mathrm{maxD},\mathrm{curD}\}$, where $\varepsilon$ is a positive real-valued parameter, referred to as the precision threshold. 
\end{itemize}
The relaxed dominance relation with $\varepsilon=0$ is equivalent to the strict dominance relation. Fig.~\ref{fig:precision} shows the approximate ML decoding error probability for the frozen set constructed with the precision threshold $\varepsilon\in\{ 0.0,0.0001,0.001,0.005,0.01\}$, the corresponding curves contain $180$, $66$, $55$, $45$ and $26$ frozen sets, respectively. It can seen that the frozen set performance deteriorates when $\varepsilon$ is large. We further proceed with $\varepsilon= 0.001$ that allows to reduce the frozen set design complexity without performance degradation. 

\subsection{Sensitivity to Interpolated Bound Parameter}

\begin{figure}
    \centering \includegraphics[width=0.5\textwidth]{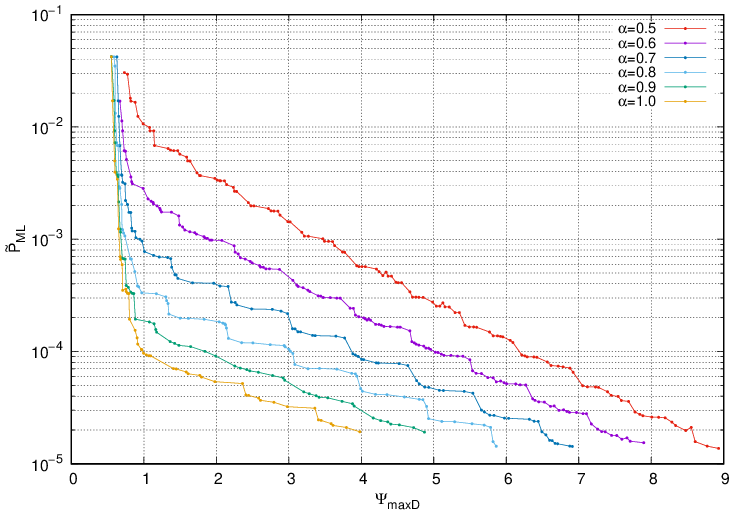} 
    \caption{Sensitivity to the interpolated bound parameter 
    }
    \label{fig:entropy}
\end{figure}

\begin{figure}
    \centering \includegraphics[width=0.5\textwidth]{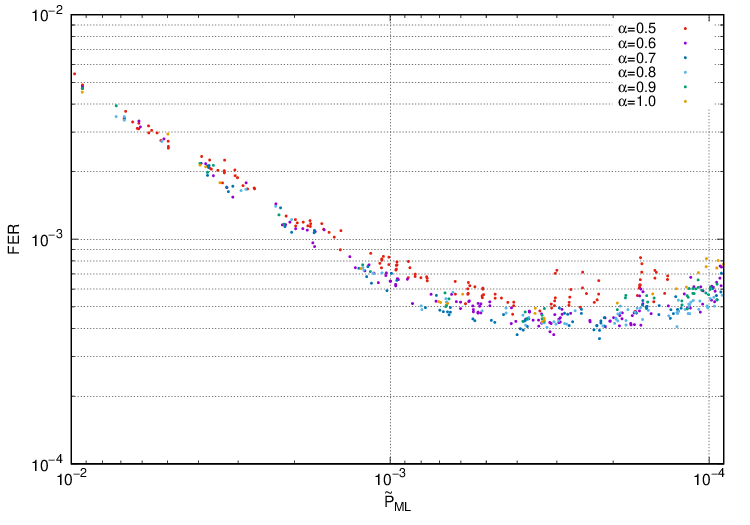} 
    \caption{Sensitivity to the interpolated bound parameter 
    }
    \label{fig:FER_SCL_entropy}
\end{figure}

$\Psi_{\mathrm{maxD}}$ characterizes the complexity of near ML decoding. For a given frozen set, $\Psi_{\mathrm{maxD}}$ is equal to $\max_{m\in [N]} \bar D^{\mathrm{int}}_m$, where $\bar D^{\mathrm{int}}_m$ 
is the interpolated bound defined in Eq.~\eqref{eq:Dint}. It can be seen from Eq.~\eqref{eq:Dint} that the interpolated bound $\bar D^{\mathrm{int}}_m$ is parameterized by $\alpha$, which is a real-valued coefficient that varies between $0$ and $1$. When $\alpha=1$, the interpolated bound $\bar D^{\mathrm{int}}_m$ coincides with the lower bound $\bar D^{\mathrm{low}}_m$. The closer $\alpha$ to $0$, the closer $\bar D^{\mathrm{int}}_m$ to the upper bound $\bar D^{\mathrm{up}}_m$. That is why the frozen set curves corresponding to higher $\alpha$ are below that for lower $\alpha$ in Fig.~\ref{fig:entropy}, where the numerical results are provided for $\alpha\in\{0.5,0.6, 0.7, 0.8, 0.9, 1.0\}$. Fig.~\ref{fig:FER_SCL_entropy} shows the FER performance of precoded polar codes with our frozen sets and randomly generated frozen bit expressions with equiprobable coefficients $0$ and $1$. The FER performance is evaluated under SCL decoding with list size $64$. The average FER SCL in the vicinity of minimum are as follows:
\begin{itemize}
\item $0.000616$ for $\alpha=0.5$
\item $0.000493$ for $\alpha=0.6$
\item $0.000465$ for $\alpha=0.7$
\item $0.000470$ for $\alpha=0.8$
\item $0.000535$ for $\alpha=0.9$
\item $0.000562$ for $\alpha=1.0$
\end{itemize}
where the averaging is performed over frozen sets with TSB $\widetilde P_{\mathrm{ML}}$ between $10^{-3}$ and $10^{-4}$. The average FER SCL first decreases, reaches the minimum at $\alpha=0.7$ and then increases. We further use $\alpha=0.7$. Note that neighboring values of $\alpha$ also provide competitive performance.   

\subsection{frozen Set Constraints: Subset and Superset}
\label{sNumParam}

\begin{figure}
    \centering \includegraphics[width=0.5\textwidth]{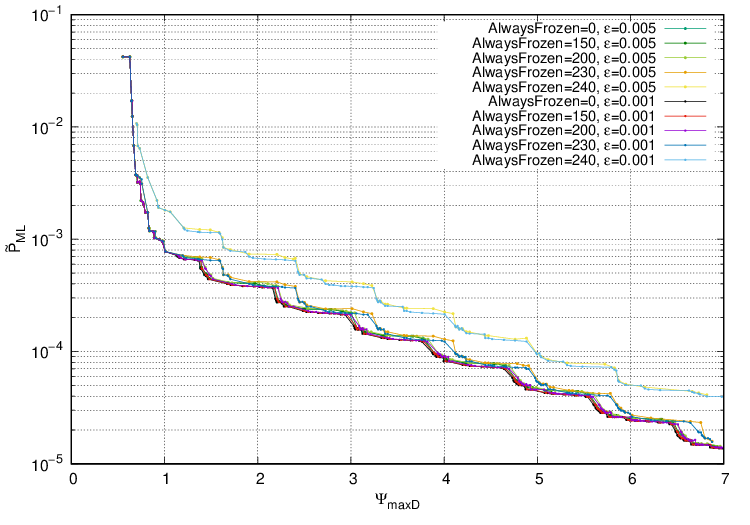} 
    \caption{The effect of always frozen bits on the frozen set performance
    }
    \label{fig:FER_constraints}
\end{figure}

\begin{figure}
    \centering \includegraphics[width=0.5\textwidth]{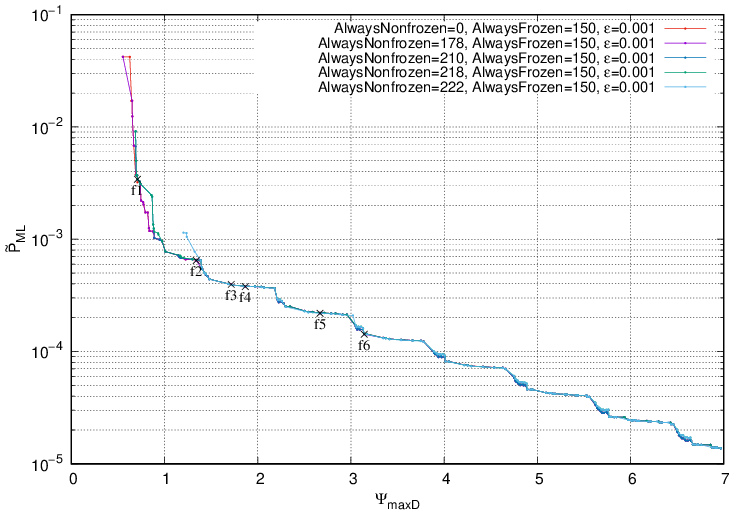} 
    \caption{The effect of always nonfrozen bits on the frozen set performance
    }
    \label{fig:FER_constraints_sub}
\end{figure}

In Section~\ref{sConstr}, we introduced constraints on the frozen set structure, specified by $\mathbf{s}_0,\dots,\mathbf{s}_{N-1}$ with $\mathbf{s}_i\in\{\{0\},\{1\},\{0,1\}\}$, where $\mathbf{s}_i=\{1\}$ means that the $i$-th bit is always frozen (index $i$ belongs to every frozen set), $\mathbf{s}_i=\{0\}$ means that the $i$-th bit is always nonfrozen (index $i$ does not belong to any frozen set), and $\mathbf{s}_i=\{0,1\}$ otherwise.
Fig.~\ref{fig:FER_constraints} illustrates the performance of $(N=512,K=256)$ frozen sets generated by Algorithm~\ref{alg:ML_D_Alg} with the number of always frozen bits equal to $0$, $150$, $200$, $230$ and $240$. The locations of these bits were obtained as 
the bit-channel indices with the lowest reliabilities, which were computed using the Gaussian approximation of density evolution \cite{trifonov2012efficient}. 
It can be seen from Fig.~\ref{fig:FER_constraints} that $0-200$ always frozen bits have negligible affect on the performance, while $>200$ always frozen bits lead to significant performance degradation. Note that if the number of always frozen bits is $N-K=256$, the remaining $K=256$ bits must be nonfrozen. We further consider frozen sets with $150$ always nonfrozen bits since this number provides a considerable reduction in computational complexity almost without performance degradation.

Fig.~\ref{fig:FER_constraints_sub} illustrates the performance of $(N=512,K=256)$ frozen sets with the number of always nonfrozen bits $0$, $178$, $210$, $218$, and $222$. These bits correspond to highly reliable bit-channel indices with large Hamming weight. Mathematically, $R\cap\{i\in [N]|\; \wt(i)>l\}\setminus (D'\cup D)$, where $D$ is the set of $d$ largest bit-channel indices with Hamming weight $l+1$, $D'$ is the set of $d$ bit-channel indices of Hamming weight $l+1$ with the lowest reliabilities, and $d$ is an integer parameter. By varying the value of $d$, we regulate the number of always nonfrozen bits. It can be seen from Fig.~\ref{fig:FER_constraints_sub} that frozen sets designed with less than $180$ always nonfrozen bits perform well for all $\Psi_{\mathrm{maxD}}$, while frozen sets with more always nonfrozen bits are inferior for low $\Psi_{\mathrm{maxD}}$. 

\subsection{Complexity}

\begin{table*}
\centering{
\caption{Complexity of Algorithm~\ref{alg:ML_D_Alg} with various configurations of parameters}
\label{tab:compl}
\centering{
\scriptsize
\renewcommand{\arraystretch}{1.25}
\begin{tabular}{|l|l|l|r|r|r|r|r|r|r|r|r|} \hline
\multicolumn{3}{|c|}{}  & \multicolumn{5}{c|}{AlwaysNonfrozen=0} & \multicolumn{4}{c|}{AlwaysFrozen=150} \\ \cline{4-12}
\multicolumn{3}{|c|}{Complexity for $(N,K)=(512,256)$}  & \multicolumn{5}{c|}{ AlwaysFrozen} & \multicolumn{4}{c|}{AlwaysNonfrozen} \\ 
\multicolumn{3}{|c|}{$T_{\mathrm{PeML}}=\infty$}  & 0 & 150 & 200 & 230 & 240 
&  178 & 210 & 218 & 222 
\\ \hline
&&Time (seconds) & 94.92 & 28.70 & 30.21 & 11.23 & 4.1 & 12.63 & 11.74 & 7.70 & 7.71 \\\cline{3-12}
&\multirow{3}{*}{\rotatebox{90}{$\varepsilon=0.0$}}&Memory consumption (KB) & 5749&	2404&	2251&	1218&	648&	1354&	1168&	1114&	1046
 \\ \cline{3-12}
&&Number of output frozen sets & 912 & 498 & 495 & 272 & 181 & 495 & 481 & 469 & 408\\ \cline{3-12}
&&$\mathrm{average}(|\mathbf{F}_i|)$ & 169.91 & 200.62 & 331.41 & 327.82 & 267.02 & 126.38 & 104.71 & 84.70 & 68.23  \\ \cline{3-12}
\multirow{8}{*}{\rotatebox{90}{$T_{\mathrm{maxD}}=7.0$}}&&$\max\left(\sum_{i=0}^{|\mA^{\mathrm{all}}|-K}|\mathbf{F}_i|\right)$ & 66908 & 35550 & 36594 & 21048 & 11439 & 29497 & 27815 & 27167 & 25813  \\ \cline{2-12}
&&Time (seconds) & 6.20 & 5.75 & 4.73& 3.88 & 1.36 & \textbf{3.16} & 2.70 & 2.1 & 1.7 \\\cline{3-12}
&\multirow{3}{*}{\rotatebox{90}{$\varepsilon=0.001$}}&Memory consumption (KB) & 933&	637	&622	&450&	243&	\textbf{414}&	365&	340&	327
 \\ \cline{3-12}
&&Number of output frozen sets & 176 & 175 & 182& 145 & 102 & \textbf{172} & 162 & 150 & 128 \\ \cline{3-12}
&&$\mathrm{average}(|\mathbf{F}_i|)$ & 29.72 & 63.63 & 111.56& 152.12 & 124.93 & \textbf{37.75} & 32.29 & 26.07 & 21.75  \\ \cline{3-12}
&&$\max\left(\sum_{i=0}^{|\mA^{\mathrm{all}}|-K}|\mathbf{F}_i|\right)$ & 10852 & 9414 & 10107& 7779 & 4287 & \textbf{9030} & 8684 & 8291 & 8080 \\ \cline{2-12}
&&Time (seconds) & 1.81 & 1.21  &  0.98& 0.67  & 0.38 & 0.92 & 0.82 & 0.75 & 0.71 \\\cline{3-12}
&\multirow{3}{*}{\rotatebox{90}{$\varepsilon=0.005$}}&Memory consumption (KB) &545&	282&	201&	141&	93&	163&	147&	141&	135
 \\ \cline{3-12}
&&Number of output frozen sets & 81 & 81 & 82 & 73 & 57 & 81 & 73 & 75 & 63\\ \cline{3-12}
&&$\mathrm{average}(|\mathbf{F}_i|)$ & 12.71 & 25.85 & 40.39&58.55 & 58.09 & 14.24 & 11.72 & 10.07 & 8.50 \\ \cline{3-12}
&&$\max\left(\sum_{i=0}^{|\mA^{\mathrm{all}}|-K}|\mathbf{F}_i|\right)$ & 6343 & 4164 & 3271&2436 & 1635 & 3561 & 3490 & 3444 & 3344   \\ \hline
\multirow{5}{*}{\rotatebox{90}{$T_{\mathrm{maxD}}=3.5$}}&&Time (seconds) & 1.06 & 0.57 & 0.45& 0.28 & 0.18 & \textbf{0.75} & 0.49 & 0.58 & 0.41 \\\cline{3-12}
&\multirow{3}{*}{\rotatebox{90}{$\varepsilon=0.001$}}&Memory consumption (KB) & 376 &	197&	127&	161&	80&	\textbf{102}&	90&	84&	71
 \\ \cline{3-12}
&&Number of output frozen sets & 73 & 73 & 73& 65 & 52 & \textbf{70} & 60 & 58 & 39 \\ \cline{3-12}
&&$\mathrm{average}(|\mathbf{F}_i|)$ & 7.65 & 15.45 & 22.86& 35.94 & 38.49 & \textbf{7.81} & 5.69 & 4.84 & 3.55  \\ \cline{3-12}
&&$\max\left(\sum_{i=0}^{|\mA^{\mathrm{all}}|-K}|\mathbf{F}_i|\right)$ & 4380 & 2918 & 2070& 2780 & 1418 & \textbf{1592} & 1486 & 1418 & 1200 \\ \hline
\end{tabular} 
}}
\end{table*}

Table~\ref{tab:compl} shows the complexity of Algorithm~\ref{alg:ML_D_Alg} for $(N=512,K=256)$ with various configurations of parameters.
Specifically, we consider precision threshold $\varepsilon\in\{0.0,0.001,0.005\}$, number of always frozen bits $\mathrm{AlwaysFrozen}\in\{0,150,200,230,240\}$ and number of always nonfrozen bits $\mathrm{AlwaysNonfrozen}\in\{0,178,210,218,222\}$.    
It can be seen that the precision threshold $\varepsilon$ has significant influence on the complexity. 
The higher $\varepsilon$, the lower execution time measured in seconds. The results are provided for $T_{\mathrm{maxD}}=3.5$ and $T_{\mathrm{maxD}}=7.0$ that suffice to generate frozen sets for SCL with $L\leq 128$ and $L$ approaching the ML performance, respectively. We run our non-parallel C++ implementation on an Intel Xeon Gold 6448H CPU 2.4 GHz. The precision threshold $\varepsilon=0.001$ provides the same $\tP_{\mathrm{ML}}$ as $\varepsilon=0.0$ with significantly lower execution time. A further complexity reduction is achieved by $\varepsilon=0.005$ at the expense of slight performance degradation. It can be also seen from Table~\ref{tab:compl} that the execution time generally decreases with increasing number of always frozen/nonfrozen bits. This is because there exist $\binom{N-\mathrm{AlwaysFrozen}-\mathrm{AlwaysNonfrozen}}{N-K-\mathrm{AlwaysFrozen}}$ frozen sets satisfying constraints imposed by always frozen/nonfrozen bits, and this number decreases with increasing $\mathrm{AlwaysFrozen}+\mathrm{AlwaysNonfrozen}$. Note that the values for $\varepsilon=0.001$, $\mathrm{AlwaysFrozen}=150$ and $\mathrm{AlwaysNonfrozen}=178$ are bold to indicate that this configuration provides a considerable complexity reduction without any noticeable performance degradation compared to the unconstrained configuration: $\varepsilon=0.0$, $\mathrm{AlwaysFrozen}=0$ and $\mathrm{AlwaysNonfrozen}=0$. For example, the execution time is $0.75$ second for constructing $70$ Pareto-optimal frozen sets for SCL with $L\leq 128$ ($T_{\mathrm{maxD}}= 3.5$). The execution time is $3$ seconds for constructing all $172$ output Pareto-optimal frozen sets for SCL with all $L$ ($T_{\mathrm{maxD}}= 7.0$). This is much less than 6 seconds for constructing a single Pareto-optimal frozen set in \cite{milos2025pareto}. 

In Section~\ref{sComplAnalysis}, we estimated the overall time complexity of Algorithm~\ref{alg:ML_D_Alg} in terms of the number of elementary operations such as multiplications and additions. The overall time complexity  is roughly estimated as $ (|\mA^{\mathrm{all}}|-K+1)\mathrm{average}(|\mathbf{F}_i|)(6 (N+K-|\mA^{\mathrm{fix}}|) +5 K \log_2(2\cdot\mathrm{average}(|\mathbf{F}_i|)))$ elementary operations on real numbers, where $|\mA^{\mathrm{fix}}|=\mathrm{AlwaysNonfrozen}$ and $|\mA^{\mathrm{all}}|=N-\mathrm{AlwaysFrozen}$. The value of $\mathrm{average}(|\mathbf{F}_i|)$ is provided in Table~\ref{tab:compl}. In Section~\ref{sComplAnalysis}, we also estimated the overall space complexity of Algorithm~\ref{alg:ML_D_Alg} in terms of the number of bits required to store.  The space complexity is estimated as $(|\mA^{\mathrm{all}}\setminus\mA^{\mathrm{fix}}|+3Y)\cdot \max\left(\sum_{i=0}^{|\mA^{\mathrm{all}}|-K}|\mathbf{F}_i|\right)$ bits, where $|\mA^{\mathrm{all}}\setminus\mA^{\mathrm{fix}}|=N-\mathrm{AlwaysFrozen}-\mathrm{AlwaysNonfrozen}$, and $Y=64$ is the number of bits required to store for a real number. The values of $\max\left(\sum_{i=0}^{|\mA^{\mathrm{all}}|-K}|\mathbf{F}_i|\right)$ and overall space complexity (memory consumption in KB) are provided in Table~\ref{tab:compl}.

\subsection{Performance of the Proposed Frozen Sets}

\begin{figure*}[t]
    \centering
    \subfloat[$L=16$, $E_b/N_0=2.2$ dB\label{fig:averFER_SCL16}]{%
        \includegraphics[width=0.3\textwidth]{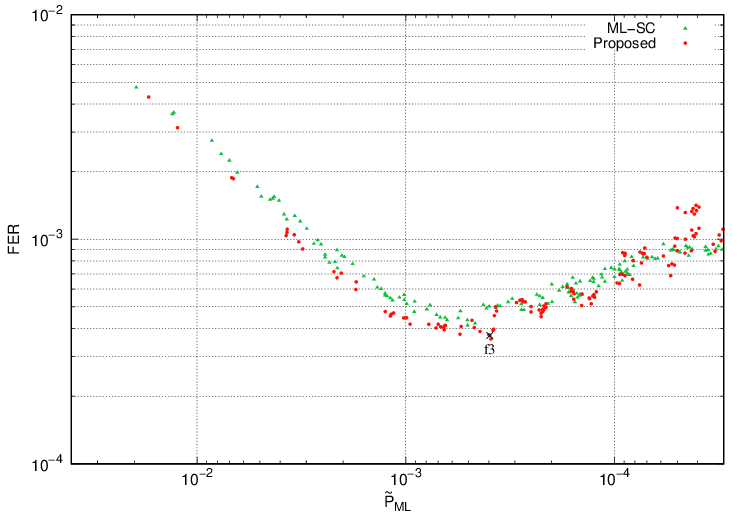}
    }
    \hfill
    \subfloat[$L=64$, $E_b/N_0=2.1$ dB\label{fig:averFER_SCL64}]{%
        \includegraphics[width=0.3\textwidth]{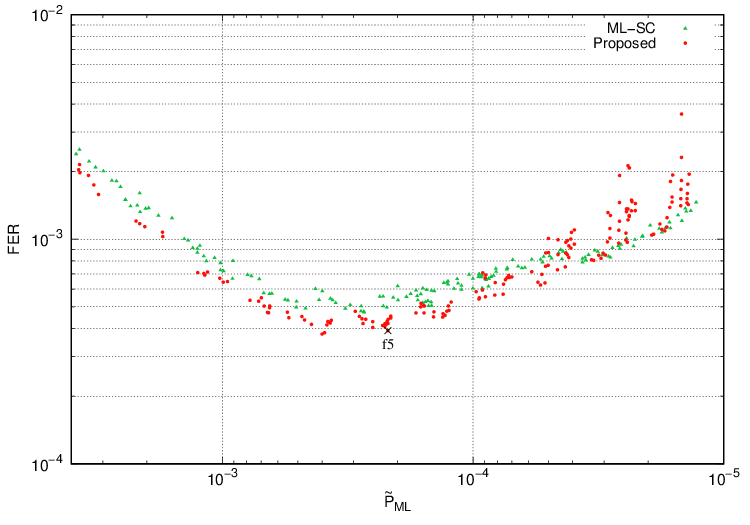}
    }
    \hfill
    \subfloat[$L=128$, $E_b/N_0=1.9$ dB\label{fig:averFER_SCL128}]{%
        \includegraphics[width=0.3\textwidth]{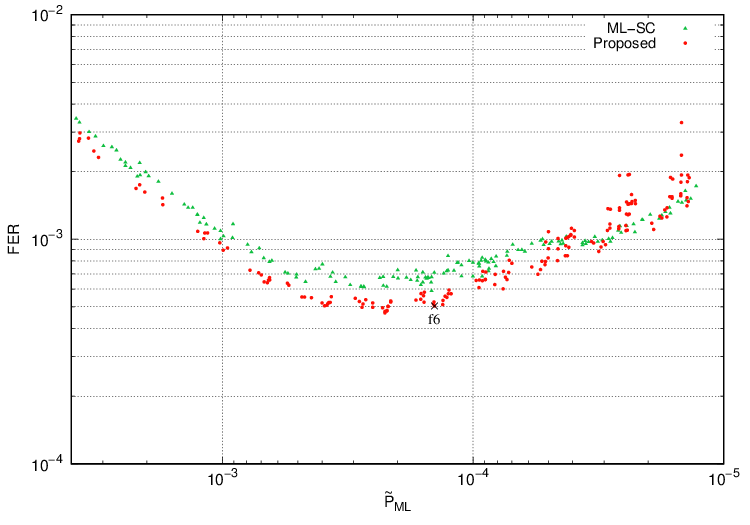}
    }
    \caption{The average FER performance of $(512,256)$ precoded polar codes with the Pareto-optimal frozen sets and randomly generated frozen bit expressions under SCL decoding with list size $L$} 
    \label{fig:averFER}
\end{figure*}

In this section, we provide SCL decoding results for the proposed Pareto-optimal frozen sets, generated as described in Section~\ref{sNumParam}. 

Fig.~\ref{fig:averFER} shows the FER performance of precoded polar codes with the proposed frozen sets decoded by the conventional SCL decoder \cite{tal2015list}. 
We provide results for polar codes with near-uniformly distributed frozen bit expressions. The coefficients for the frozen bit expressions 
were randomly generated with equiprobable $0$ and $1$. To mitigate the dependency of the FER performance on a particular coefficient realization, we generated new coefficients for every decoding attempt. The number of codes and decoding attempts for every frozen set is equal to $1000$. Thus, the FER performance of every frozen set is averaged over $1000$ codes. Each point in Fig.~\ref{fig:averFER} corresponds to a single frozen set but $1000$ codes.   

For comparison, we evaluated frozen sets generated by \cite[Algorithm 1]{milos2025-ML-SC} 
that guarantees to produce frozen sets with the best possible trade-offs between 
the closed-form bounds on the SC and ML decoding error probabilities. 
Thus, \cite[Algorithm 1]{milos2025-ML-SC} generates Pareto-optimal frozen sets 
for the two objectives: SC and ML decoding error probability estimates. 
Therefore, these frozen sets are further referred to as ML-SC Pareto-optimal. 
Fig.~\ref{fig:averFER} show 
that the proposed frozen sets demonstrate lower FER SCL than the ML-SC frozen sets,
implying superiority of the proposed frozen sets.
Table~\ref{tab:minFER} shows the minimum FER SCL obtained from 
Fig.~\ref{fig:averFER} and 
similar figures for other $L$. 
It can be seen from Table~\ref{tab:minFER} 
that the proposed frozen sets match or surpass the FER performance of the ML-SC frozen sets. Specifically, they match the FER performance for small $L$ and surpass it for large $L$.   
\begin{table*}
\caption{The FER performance of precoded polar codes under SCL decoding}
\label{tab:minFER}
\centering{
\scriptsize
\begin{tabular}{|c|c|c|c|c|c|c|c|} 
\hline
Type of &\multicolumn{7}{c|}{SCL $L$ and $E_b/N_0$}\\ 
frozen sets&2, 2.75&4, 2.6&8, 2.4&16, 2.2&32, 2.1&64, 2.0&128, 1.9\\ \hline
Proposed&0.00086&0.00033&0.00028&0.00036&0.00033&0.00038&0.00047 \\ \hline
ML-SC&0.00085&0.00037&0.00029&0.00041&0.00037&0.00047&0.00060 \\ \hline
\end{tabular} 
}
\end{table*}
We conclude that the proposed frozen sets outperform the ML-SC Pareto-optimal frozen sets under SCL decoding with $L\geq 2$. 

\begin{figure}
    \centering
    \includegraphics[width=0.5\textwidth]{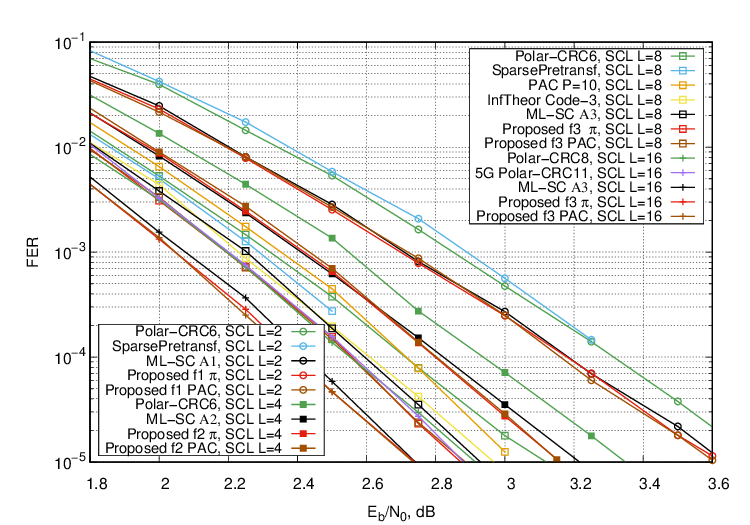} 
    \caption{Performance comparison with the state-of-the-art for SCL with $L\in\{2,4,8,16\}$
    }  
    \label{fig:FER-SNR_LowL}
\end{figure}

\begin{figure}
    \centering
    \includegraphics[width=0.5\textwidth]{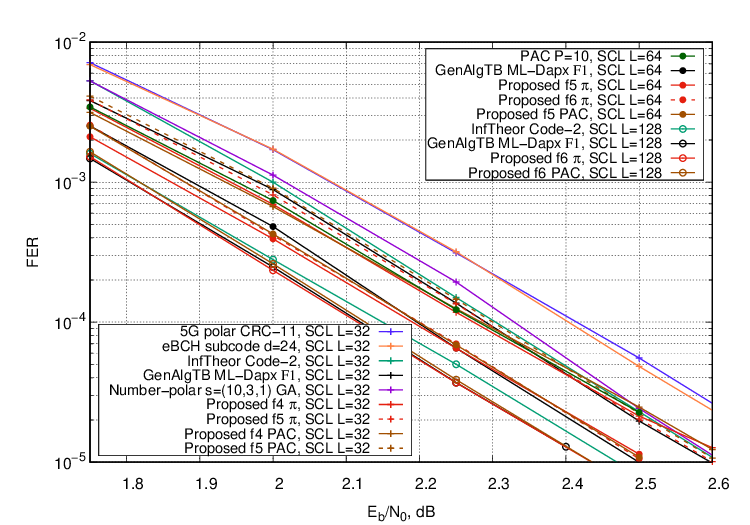} 
    \caption{Performance comparison with the state-of-the-art for SCL with $L\in\{32,64,128\}$
    }  
    \label{fig:FER-SNR_MediumL}
\end{figure}

Figs.~\ref{fig:FER-SNR_LowL}--\ref{fig:FER-SNR_MediumL} show 
the FER performance of individual $(512,256)$ precoded polar codes with the proposed frozen sets and deterministic frozen bit expressions and PAC codes with the proposed frozen sets in comparison with the state-of-the-art codes under SCL decoding. The codes are labeled as follows: 
\begin{itemize}
\item \textbf{Proposed f\#} -- code with the proposed frozen set f\#, indicated in Figs.~\ref{fig:FER_constraints_sub}~and~\ref{fig:averFER}. 
For every frozen set f\#, we consider codes
of two types:
\begin{itemize}
\item $\boldsymbol{\pi}$ --
precoded polar codes with near-uniformly distributed frozen bit expressions 
obtained using deterministic approach\footnote{
Calculation of the frozen bit values $u_i$ for all $i$ from frozen set $\mF$:

\begin{algorithmic}
\footnotesize
\setstretch{0.8}
\STATE $t\leftarrow 0$
\FOR {$i\in\mF$} 
    \STATE $A\leftarrow \{0,\dots,i-1\}\setminus\mF$
    \STATE $u_i\leftarrow\sum_{j\in A}u_{j}\cdot\omega_{t\mathrm{++}}$
\ENDFOR
\end{algorithmic}
where $t++$ denotes the increment $t\leftarrow t+1$, and $(\omega_0,\omega_1,\omega_2,\omega_3,\dots)$ is the binary expansion of $\frac{104348}{33215}$ that is easy to calculate.}, 
where the expression coefficients are obtained from the binary expansion 
of the rational approximation $\pi \approx\frac{104348}{33215}$ 
rather than random numbers. This is for reproducibility. 
Note that \cite{milos2025pareto,milos2025-ML-SC} employ the same approach 
to generate expression coefficients. 
The main advantages of such frozen bit expressions: they are near-uniformly distributed, compactly specified and easily reproducible.  
\item \textbf{PAC} -- PAC codes with the following polynomials of degree nine: 
\begin{itemize}
\item $L=2$: $x^9+x^8+x^6+x^5+x+1$ for $f1$,
\item $L=4$: $x^9+x^6+x^5+x^2+x+1$ for $f2$,
\item $L=8$: $x^9+x^6+x^3+x+1$ for $f3$,
\item $L=16$: $x^9+x^8+x^6+x^5+x^3+1$ for $f3$, 
\item $L=32$:  $x^9+x^8+x^5+x^3+x^2+1$ for $f4$ 
and $x^9+x^7+x^4+x^2+x+1$ for $f5$,  
\item $L=64$: $x^9+x^8+x^5+x^3+x^2+1$ for $f5$, 
\item $L=128$: $x^9+x^8+x^7+x^6+x^5+x^4+x^3+x+1$ for $f6$, 
\end{itemize} 
where the polynomials were selected by minimizing the number of minimum-weight codewords and FER SCL for given f\#. 
\end{itemize}
\item \textbf{ML-SC A\#} -- precoded polar codes 
for small-list SCL from \cite{milos2025-ML-SC}. 
\item \textbf{GenAlgTB ML-Dapx F\#} -- precoded polar codes 
for large-list SCL from \cite{milos2025pareto} that were optimized using a genetic algorithm. 
\item \textbf{5G polar CRC11} -- concatenated code with inner polar code and outer cyclic redundancy check code (polynomial degree 11) from 5G New Radio \cite{polarNR2018}. 
\item \textbf{Polar-CRC6 and Polar-CRC8} -- 
concatenated codes with inner polar codes and outer cyclic redundancy check codes (CRC),  where polar code frozen sets were obtained using Gaussian approximation \cite{trifonov2012efficient} with $E_b/N_0$ $3.25,3.0,2.75,2.5$ for SCL $L$ $2,4,8,16$, respectively. CRC6 and CRC8 are specified by the following polynomials:
\begin{itemize}
\item $L=2$: 
$x^6+x^5+x^3+x^2+x+1$ \cite{wiki:CRC},
\item $L=4$: 
$x^6+x^5+x^2+x+1$ \cite{wiki:CRC},
\item $L=8$: 
$x^6+x+1$ \cite{wiki:CRC},
\item $L=16$:  $x^8+x^7+x^6+x^5+x^4+x^3+1$ \cite{Chiu2020}.
\end{itemize}
The polynomials and $E_b/N_0$ were selected by minimizing FER under SCL over six CRC6 polynomials and ten CRC8 polynomials from \cite{polarNR2018,wiki:CRC,Chiu2020}.   
\item \textbf{InfTheor Code-2} and \textbf{Code-3} -- polar codes with random frozen bit expressions from \cite[Figures 5 and 6]{Coskun2022InfTheor}. Frozen sets of these codes were constructed to have a low $\max_{m\in [N]}\bar D^{\mathrm{low}}_m$ for $\bar D^{\mathrm{low}}_m$ defined in Eq.~\eqref{eq:lower}. 
\item \textbf{Number-polar s=(\_,\_,\_) GA} -- precoded polar codes from \cite[Fig. 7a]{milos2024Reinf}.
\item \textbf{PAC P=10}
-- PAC code from \cite[Fig. 5a]{Chiu2023DesignP}.  
\item \textbf{SparsePretransf} -- precoded polar code from \cite[Fig. 10]{Choi2025}. 
\item \textbf{eBCH subcode d=\_} -- polar subcode of an extended BCH code with the minimum distance \textbf{d} \cite{trifonov2016subcodes}.
\end{itemize}
Figs.~\ref{fig:FER-SNR_LowL}--\ref{fig:FER-SNR_MediumL} illustrate that 
PAC and precoded polar codes with the proposed frozen sets surpass or 
match the performance of 
the state-of-the-art codes under SCL with various $L\geq 2$. 
In contrast with the proposed approach, existing state-of-the-art designs 
typically rely on heuristic techniques without optimality guarantees 
and are optimized for either small or large SCL list sizes, but not 
for the full range of list sizes.
It can be seen that the curves for the proposed PAC and precoded polar codes almost 
coincide, meaning that these codes have almost identical performance under SCL. 
PAC codes are better suited for practical applications than precoded polar codes 
with near-uniformly distributed frozen bit expressions due to their low encoding complexity. 
Specifically, the encoding complexity of PAC codes is $O(N\mu+N\log(N))$, 
where $N$ is the code length and $\mu$ is the polynomial degree, which is equal to $9$ for the codes in Figs.~\ref{fig:FER-SNR_LowL}--\ref{fig:FER-SNR_MediumL}. Note that the encoding complexity of polar-CRC codes with polynomial degree $\mu$ is also $O(N\mu+N\log(N))$. The encoding complexity of precoded polar codes with near-uniformly distributed frozen bit expressions is $O(KN)$. Therefore, PAC codes are often compared with polar-CRC codes rather than more sophisticated constructions of precoded polar codes. Figs.~\ref{fig:FER-SNR_LowL}--\ref{fig:FER-SNR_MediumL} show that the proposed PAC codes provide substantially superior performance compared to polar-CRC codes.   

\section{Conclusion}
 
This paper presented a low-complexity algorithm guaranteeing Pareto-optimal 
frozen sets for precoded polar codes under SCL decoding with any list size. The 
proposed approach uses the ML decoding error probability bound and 
interpolated bound on average SCL list size, providing theoretical optimality 
guarantees previously unavailable in the published research. Through recursive frozen 
set construction and efficient pruning strategies, the algorithm achieves 
computational efficiency: generating Pareto-optimal frozen sets for 
code length $512$ and all SCL $L$ in just three seconds. SCL decoding simulations demonstrate 
that PAC codes and precoded polar codes with the proposed frozen sets 
outperform or match state-of-the-art designs in FER across decoding list sizes greater than one. 

\section*{Acknowledgment}

The author wrote the entire manuscript independently and 
used Claude Haiku 5.5 solely to refine the grammar and sentence structure of 
the original text in the Abstract, Introduction, Preliminaries, and Conclusion. 
Following these minor linguistic edits, the author verified that the original meaning 
and technical accuracy were preserved and takes full responsibility for the final publication.



\begin{IEEEbiography}[{\includegraphics[width=1in,height=1.25in,clip,keepaspectratio]{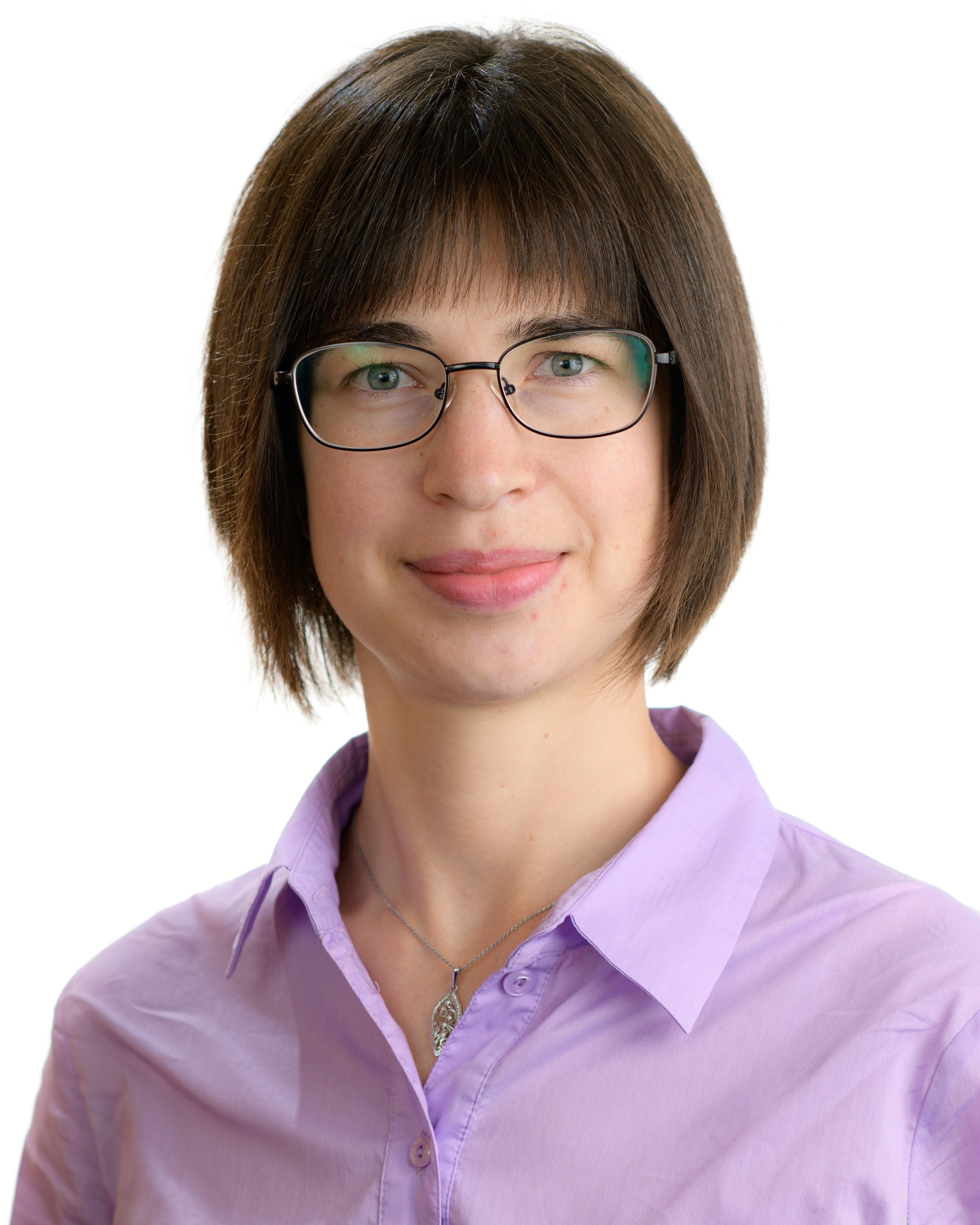}}]{Vera Miloslavskaya} (Member, IEEE) received B.Sc., M.Sc. and PhD degrees in 2010, 2012 and 2015, respectively. 
From 2018 to 2024, she was a Postdoctoral Research Associate with the School of Electrical and Computer Engineering at the University of Sydney, Australia. Since 2024, she has been a Lecturer with the
School of Science and Technology at the University of New England, Australia. Her research interests include error-correction coding, information theory, artificial intelligence and their applications
in telecommunications and storage systems.
\end{IEEEbiography}

\end{document}